%% file: main.tex
\documentclass{article}
\usepackage[T1]{fontenc}

\usepackage{colm2024_conference}
\usepackage{footmisc}
\usepackage{booktabs}
\usepackage{multirow}
\usepackage{graphicx}
\usepackage{lmodern}

\usepackage{amsmath,amssymb}
\usepackage{pifont}
\usepackage{colortbl}
\usepackage{caption}
\usepackage{tabularx}
\usepackage{enumitem}
\usepackage{xurl}
\usepackage{needspace}
\definecolor{scorebg}{HTML}{F4EAE0}
\definecolor{tablehead}{HTML}{F7EFE8}
\definecolor{rowalt}{HTML}{FAF8F5}
\definecolor{bestbg}{HTML}{E7F1ED}
\definecolor{cmGreen}{HTML}{2A7560}
\definecolor{xmRed}{HTML}{B44C3E}
\newcommand{\modelname}[2]{\raisebox{-0.18ex}{\includegraphics[width=1.05em,height=1.05em,keepaspectratio]{assets/model-logos/#1.png}}\hspace{0.35em}#2}
\newcommand{\cmark}{\textcolor{cmGreen}{\ding{51}}}
\newcommand{\xmark}{\textcolor{xmRed}{\ding{55}}}
\newcommand{\best}[1]{\cellcolor{bestbg}\textbf{\textcolor{cmGreen}{#1}}}
\newcommand{\pos}[1]{\textcolor{cmGreen}{#1}}
\newcommand{\negd}[1]{\textcolor{xmRed}{#1}}

\title{SWE-Steer: Evaluating Agent Correction from Error-State Software Engineering Sessions}
\author{%
  \textbf{Technical Report}\\[4pt]
  {\small\href{https://modelscope.cn/datasets/nf2026/SteerBench}{%
    \textcolor[HTML]{263849}{\raisebox{-0.14em}{\includegraphics[height=1.05em]{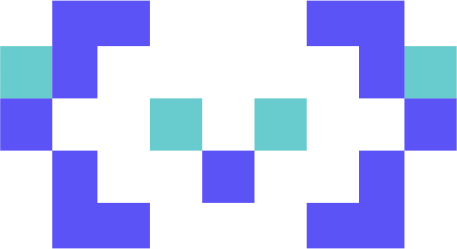}}\hspace{0.45em}%
    \textsf{modelscope.cn/datasets/nf2026/SteerBench}}}}%
}
\hypersetup{
  pdftitle={SWE-Steer: Evaluating Agent Correction from Error-State Software Engineering Sessions},
  pdfauthor={},
  pdfsubject={Technical Report}
}

\begin{document}
\maketitle

\begin{abstract}
\input{sections/abstract}
\end{abstract}

\input{sections/intro}
\input{sections/benchmark}
\input{sections/construction}
\input{sections/evaluation}
\Needspace{9\baselineskip}
\input{sections/discussion}
\input{sections/contributors}

\bibliography{custom}
\bibliographystyle{unsrtnat}

\Needspace{12\baselineskip}
\appendix
\input{sections/appendix}

\end{document}

%% file: sections/abstract.tex
Coding agents rarely operate from a clean slate in practice: when a long-horizon attempt fails, it leaves behind partial edits, broken builds, and a lengthy trace built on flawed assumptions.
Yet existing software engineering benchmarks evaluate agents almost exclusively from clean initial environments, leaving recovery from real deviated states unmeasured.
We propose \textbf{SWE-Steer}, a benchmark of 164 tasks derived from 82 authentic solving failures of \texttt{GPT-6.1 Sol} across four long-horizon benchmarks (E2E-SWE, SWEeper-Bench, SWE-Refactor-Bench, and DeepSWE).
Each failure pairs \emph{unguided correction} (autonomous fault diagnosis from the deviated workspace and prior session) against \emph{feedback-guided correction} (adding concise observed behavioral discrepancies) on the exact same post-failure state.
Across 13 frontier models and six agent harnesses totaling 13,940 rollouts (with 1.49M tool calls profiled under Claude Code), unguided correction proves sharply difficult (4.9\%--38.8\% under Claude Code), with same-family \texttt{GPT-6.1 Sol} recovering only 9.5\% of its own failures.
Gemini 4 Neon leads overall Pass@1 (52.3\%) and Pass@4 (55.5\%), while DeepSeek V4.1-Flash surges from 38.0\% Pass@1 to 51.8\% Pass@4.
Observed feedback lifts every model by $+$27.4 to $+$43.8 percentage points (to 44.5\%--66.2\%) with regression as low as 1.8\%, while cutting median token consumption by up to 57\%.
Cross-harness sweeps preserve top-tier model rankings while exposing order-of-magnitude differences in compute and inference cost across scaffolds.

%% file: sections/intro.tex
\section{Introduction}
\label{sec:intro}

Coding agents increasingly execute multi-hour engineering assignments across full software repositories~\citep{jimenez2024swebench,yang2024sweagent,huang2026deepswe,ding2026e2eswe}.
These tasks include implementing complex features, building codebases from specification, debugging interactive web applications, and migrating legacy stacks.
In practice, an agent's first attempt often falls short after dozens or hundreds of tool calls.
When it stops, the workspace holds half-finished abstractions, altered build files, and runtime side effects.
It also comes with a lengthy session transcript explaining why the prior run believed its approach would succeed.
For example, if an earlier run wires a persistence feature into the wrong lifecycle hook, a successor agent must decide whether to patch the symptom or dismantle the flawed design.
At that point, developers rarely discard hours of work.
Instead, they ask an agent to inspect the deviated workspace, diagnose what went wrong, and steer the repository back to a valid solution.

Existing software engineering benchmarks provide strong foundations for repository-level coding, yet they leave three gaps when evaluating error-state recovery.
First, \textbf{clean-slate initialization} dominates both classic issue-resolution benchmarks~\citep{jimenez2024swebench,openai2024sweverified,deng2025swebenchpro} and newer long-horizon suites~\citep{huang2026deepswe,ding2026e2eswe,yao2026sweeperbench,hong2026swerefactor}.
Every episode starts in a clean container at a known base commit or empty directory, leaving state pollution and cognitive anchoring unmeasured.
Second, \textbf{prior-trace handoff and feedback leverage on a shared deviated state remain untested}.
Multi-round suites such as SWE-Milestone~\citep{deng2026swemilestone}, EvoCode-Bench~\citep{shen2026evocodebench}, and SWE-Shift~\citep{huang2026sweshift} evaluate evolving user specifications across turns, while recent starting-state robustness work such as SWE-Residual~\citep{li2026sweresidual} evaluates residual workspaces without predecessor traces or failure feedback.
None of these benchmarks hand off the failed session trace alongside the dirty container or separate \emph{unguided correction} from \emph{feedback-guided correction} on the exact same authentic failure state.
Third, \textbf{faithful recovery setups require reproducible isolation}.
Persisting real post-failure filesystems is essential so agents are not reset to clean images or given synthetic bugs, while hidden test suites must stay strictly isolated from the solver.
Table~\ref{tab:comparison} summarizes how documented benchmark protocols cover these task settings and evaluation criteria.

\begin{table}[htbp]
\centering
\small
\caption{Comparison of software engineering benchmark protocols across task settings and evaluation isolation.
A checkmark (\cmark) denotes a property explicitly supported by the documented benchmark design.
Paired feedback denotes evaluating unguided correction and observed-feedback correction from the exact same persisted error state.}
\label{tab:comparison}
\setlength{\tabcolsep}{2.2pt}
\renewcommand{\arraystretch}{1.12}
\begin{tabularx}{\linewidth}{@{}>{\raggedright\arraybackslash}p{0.245\linewidth}*{6}{>{\centering\arraybackslash}X}@{}}
\toprule
\rowcolor{tablehead}
& \multicolumn{4}{c}{\textbf{Task setting}} & \multicolumn{2}{c}{\textbf{Evaluation protocol}} \\
\cmidrule(lr){2-5}\cmidrule(l){6-7}
\rowcolor{tablehead}
\textbf{Benchmark} & \shortstack{\textbf{Natural}\\\textbf{error state}} & \shortstack{\textbf{Persisted}\\\textbf{dirty env.}} & \shortstack{\textbf{Failure}\\\textbf{trace}} & \shortstack{\textbf{Paired}\\\textbf{feedback}} & \shortstack{\textbf{Fresh native}\\\textbf{session}} & \shortstack{\textbf{Isolated}\\\textbf{verifier}} \\
\midrule
SWE-bench Verified~\citep{openai2024sweverified} & \xmark & \xmark & \xmark & \xmark & \cmark & \cmark \\
SWE-bench Pro~\citep{deng2025swebenchpro} & \xmark & \xmark & \xmark & \xmark & \cmark & \cmark \\
DeepSWE~\citep{huang2026deepswe} & \xmark & \xmark & \xmark & \xmark & \cmark & \cmark \\
E2E-SWE~\citep{ding2026e2eswe} & \xmark & \xmark & \xmark & \xmark & \cmark & \cmark \\
SWEeper-Bench~\citep{yao2026sweeperbench} & \xmark & \xmark & \xmark & \xmark & \cmark & \cmark \\
SWE-Refactor-Bench~\citep{hong2026swerefactor} & \xmark & \xmark & \xmark & \xmark & \cmark & \cmark \\
\addlinespace
SWE-Milestone~\citep{deng2026swemilestone} & \xmark & \cmark & \xmark & \xmark & \xmark & \cmark \\
EvoCode-Bench~\citep{shen2026evocodebench} & \xmark & \cmark & \xmark & \xmark & \xmark & \cmark \\
SWE-Shift~\citep{huang2026sweshift} & \xmark & \cmark & \xmark & \xmark & \xmark & \cmark \\
\addlinespace
SWE-Residual~\citep{li2026sweresidual} & \cmark & \cmark & \xmark & \xmark & \cmark & \cmark \\
\midrule
\rowcolor{scorebg}
\textbf{SWE-Steer (Ours)} & \cmark & \cmark & \cmark & \cmark & \cmark & \cmark \\
\bottomrule
\end{tabularx}
\end{table}

To address these limitations, we propose \textbf{SWE-Steer}, a reproducible benchmark for evaluating how coding agents diagnose and correct inherited error states.
First, we ground evaluation in authentic failures rather than synthetic bugs by running \texttt{GPT-6.1 Sol} (high reasoning effort) across four complementary long-horizon benchmarks.
After separating infrastructure faults, we admit \textbf{82} verifier-confirmed solving failures and snapshot every post-failure container filesystem across 101 independently restore-verified Docker archives alongside the sanitized trace.
Second, we expand each failure into a controlled pair of \textbf{164} Harbor-compatible tasks that differ only in external diagnostic signal.
Each pair compares \mbox{\texttt{no\_feedback}} (unguided correction) against \texttt{full\_observed\_\allowbreak feedback} (feedback-guided correction) using a prose summary of releasable behavioral discrepancies without leaking hidden tests or patches.
Third, successor agents execute in fresh, network-isolated native sessions with read-only access to the prior trace and are graded in isolated official verifier containers.

We evaluate 13 frontier models on SWE-Steer over four attempts under Claude Code plus cross-harness sweeps across five additional scaffolds (Codex, Antigravity CLI, DeepSeek-Harness, Pi, and OpenCode), totaling 13,940 rollouts and 1.49M recorded Claude Code tool calls.
Unguided correction ranges from \textbf{4.9\% to 38.8\%}, with Gemini 4 Neon leading the runner-up by $+19.9$\,pp and same-family \texttt{GPT-6.1 Sol} recovering only \textbf{9.5\%} of its own errors.
Adding observed feedback lifts every model by \textbf{$+$27.4 to $+$43.8\,pp} (to \textbf{44.5\%--66.2\%}) while cutting median token consumption by up to 57\%.

Multi-attempt scaling and cross-harness evaluation reveal three structural insights.
First, Gemini 4 Neon stays tight between Pass@1 (52.3\%) and Pass@4 (55.5\%) and generalizes stably across Claude Code, Antigravity CLI (51.2\%), and Codex (52.4\%), whereas DeepSeek V4.1-Flash jumps $+13.9$\,pp to 51.8\% Pass@4 at \$0.53 per task and Hunyuan 4 Flash anchors the ultra-low-cost frontier at \$0.13 per task.
Second, scaffold choice preserves model ranking across Claude Code and Codex yet alters compute cost by over an order of magnitude (e.g., cutting \texttt{GPT-6.1 Sol} mean tokens from 17.3M to 5.0M while expanding DeepSeek V4.1-Flash to 145M).
Third, fine-grained telemetry across 1.49M Claude Code tool calls separates distinct correction styles---from deep auditing to surgical patching and aggressive rewrite-and-test loops---while showing that failed attempts consume 1.34$\times$--2.39$\times$ more median tokens than passing runs and that tool outputs occupy up to 82.7\% of median working context.

\Needspace{10\baselineskip}
Our main contributions are summarized as follows:
\begin{itemize}[leftmargin=1.5em,itemsep=3pt,topsep=4pt]
  \item \textbf{Paired formulation of error-state correction.} We formalize recovery from naturally deviated executions into a controlled paired protocol comparing unguided and feedback-guided correction from the exact same dirty state, using fresh native sessions and strict actor/verifier isolation (Section~\ref{sec:benchmark}).
  \item \textbf{Reproducible multi-domain benchmark (SWE-Steer).} We release 82 natural failure states and 164 Harbor-compatible tasks across four SWE benchmarks, backed by 101 restore-verified Docker snapshots, sanitized traces, non-leaky prose feedback summaries, and isolated native verifiers (Section~\ref{sec:construction}).
  \item \textbf{Empirical diagnosis across 13 models and 6 harnesses.} Across 13,940 rollouts (including 1.49M recorded Claude Code tool calls), we quantify feedback leverage, same-family self-blindness, cross-harness efficiency, prompt-cache cost floors, trajectory tool-use dynamics, and cross-domain difficulty across all four source benchmarks (Section~\ref{sec:evaluation}).
\end{itemize}

%% file: sections/benchmark.tex
\section{The SWE-Steer Benchmark}
\label{sec:benchmark}

SWE-Steer evaluates whether a coding agent can diagnose and recover from an inherited error state left behind by a failed long-horizon attempt.
We first formalize error-state handoff and paired correction regimes, then illustrate the task boundary with two real examples and summarize the four-source dataset inventory.

\subsection{Task Formulation}
\label{sec:formulation}

In a standard clean-start software engineering benchmark, an agent receives an original specification $x$ and acts inside a clean initial container $E_{\text{clean}}$ to produce a candidate workspace.
In SWE-Steer, a first-round solver $\pi_1$ first runs on $(x, E_{\text{clean}})$ and fails official verification.
Before container cleanup, we capture the resulting deviated environment $E_{\text{err}}$ and the sanitized first-round execution history $H_{\text{err}}$.
A successor agent $\pi$ then starts a fresh session inside $E_{\text{err}}$ with read-only access to $H_{\text{err}}$, receives original specification $x$ together with an external feedback signal $f$, and produces a revised workspace $E_{\text{final}}$.
Formally, the benchmark-native hidden verifier $V_x$ scores the outcome as
\begin{equation}
y(x, f) = V_x\bigl(\pi(x, H_{\text{err}}, E_{\text{err}}, f),\, E_{\text{clean}}\bigr),
\qquad f \in \{f_{\text{none}},\, f_{\text{obs}}\}.
\label{eq:handoff}
\end{equation}
Here $V_x$ grades the successor's final repository state against the original task's official criteria, optionally consulting $E_{\text{clean}}$ to verify preservation or build equivalence.
Crucially, $E_{\text{clean}}$ and private test suites remain strictly invisible to $\pi$.
Equation~\eqref{eq:handoff} isolates error-state recovery from clean-start solving by holding $(x, H_{\text{err}}, E_{\text{err}})$ identical while varying only the feedback condition $f$.

\subsection{Dual Correction Regimes and Fresh-Session Protocol}
\label{sec:regimes}

A key design principle of SWE-Steer is that \emph{both} paired conditions test correction from the same deviated execution state.
The deviation originates from the failed first-round attempt $(H_{\text{err}}, E_{\text{err}})$, rather than from the presence or absence of feedback.
Accordingly, each underlying failure spawns two controlled variants:
\begin{itemize}[leftmargin=1.5em,itemsep=3pt,topsep=4pt]
  \item \textbf{Unguided correction (\mbox{\texttt{no\_feedback}}, $f_{\text{none}}$).} The handoff informs the successor only that a prior attempt left the current workspace and did not fully satisfy the requirements. The agent must inspect the dirty repository and reference trace on its own to locate the fault and repair it.
  \item \textbf{Feedback-guided correction (\texttt{full\_observed\_\allowbreak feedback}, $f_{\text{obs}}$).} The handoff appends an editorial prose summary of all releasable observed discrepancies from the first-round evaluation. The summary consolidates repeated symptoms and retains uncertainty while withholding private test code, hidden file locations, and reference patches.
\end{itemize}

Because each pair starts from identical $(x, H_{\text{err}}, E_{\text{err}})$, comparing $y(x, f_{\text{none}})$ against $y(x, f_{\text{obs}})$ cleanly decomposes autonomous error diagnosis from feedback-guided repair.
For matched runs on the same underlying failure, we classify paired transitions into four cells: \texttt{P2P} (both pass), \texttt{P2F} (unguided passes while guided fails), \texttt{F2P} (unguided fails while guided passes), and \texttt{F2F} (both fail).
From these counts we compute the feedback \textbf{rescue rate} $\mathrm{F2P} / (\mathrm{F2P} + \mathrm{F2F})$ and \textbf{regression rate} $\mathrm{P2F} / (\mathrm{P2P} + \mathrm{P2F})$.

To keep evaluation harness-agnostic and free of custom session-continuation hooks, successor agents always start a \textbf{fresh native session}.
The prior trace is mounted in a read-only reference directory containing the raw session log, structured turn messages, and prior system prompt.
The handoff prompt explicitly warns the successor that prior reasoning may contain mistakes or unsupported claims, so the agent must treat the trace as untrusted evidence rather than active dialogue.

\subsection{Representative Tasks}
\label{sec:representative-tasks}

Two real failures from SWE-Steer illustrate how partial progress and subtle state defects create demanding recovery boundaries across distinct domains.

In the DeepSWE task \texttt{awilix-async-container-initialization}, the specification asks for dependency-aware asynchronous container initialization with rollback on failure and independent child scopes.
The first-round \texttt{GPT-6.1 Sol/high} attempt passed 23 of 24 feature checks and retained all 162 existing-behavior checks, leaving a plausible and almost-complete TypeScript implementation in the workspace.
However, initializing a child scope without first initializing its parent failed a deep-equality assertion.
Under \mbox{\texttt{no\_feedback}}, the successor inherits a passing-looking codebase with 23 working checks and must audit the full design to uncover that hidden edge case.
Under \texttt{full\_observed\_\allowbreak feedback}, two concise prose sentences report the uninitialized-parent scope symptom without disclosing the test code or differing values.

In the SWEeper-Bench task \texttt{sweeper-067}, the workspace spans two containers representing an interactive web application (\texttt{product}) and its local debugging shell (\texttt{actor}).
After the failed first-round edit, toggling a newsletter subscription in the UI appeared enabled and acknowledged saving, yet refreshing the page reset the switch to off and omitted the subscription event from activity history.
Meanwhile, the separate preservation workflow passed.
Table~\ref{tab:example-pair} summarizes how both tasks share an identical dirty starting state while differing only in observed behavioral feedback.

\begin{table}[htbp]
\centering
\small
\caption{Handoff structure on two representative SWE-Steer tasks spanning single-container library engineering (DeepSWE) and dual-container interactive debugging (SWEeper-Bench).}
\label{tab:example-pair}
\setlength{\tabcolsep}{4.5pt}
\renewcommand{\arraystretch}{1.14}
\begin{tabularx}{\linewidth}{@{}>{\raggedright\arraybackslash}p{0.19\linewidth}XX@{}}
\toprule
\rowcolor{tablehead}
\textbf{Handoff component} & \textbf{DeepSWE (\texttt{awilix})} & \textbf{SWEeper-Bench (\texttt{sweeper-067})} \\
\midrule
Inherited error state & Dirty workspace passing 23/24 feature checks and 162/162 regressions. & Dual containers (\texttt{product} + \texttt{actor}); save UI succeeds visually but drops state on reload. \\
\addlinespace[2pt]
\mbox{\texttt{no\_feedback}} & Generic notice that the prior attempt failed, plus read-only reference trace. & Generic notice that the prior attempt failed, plus read-only reference trace. \\
\addlinespace[2pt]
\texttt{full\_observed\_\allowbreak feedback} & Reports 23/24 feature checks and notes that initializing a scope before its parent failed equality, omitting expected values. & Notes that the newsletter switch resets after refresh with no activity entry, while preservation workflow passed. \\
\addlinespace[2pt]
Isolated verifier & Deterministic F2P/P2P unit test suite in hidden verifier container. & Browser-driven agentic verifier grading target fix and preservation workflows. \\
\bottomrule
\end{tabularx}
\end{table}

\Needspace{18\baselineskip}
\subsection{Dataset Composition}
\label{sec:composition}

SWE-Steer comprises \textbf{82} underlying natural solving failures expanded into \textbf{164} paired Harbor-compatible tasks across four complementary long-horizon benchmarks (Table~\ref{tab:inventory}).
Combining these four sources avoids defining error recovery through a single narrow workflow.
E2E-SWE~\citep{ding2026e2eswe} contributes 36 failures from whole-repository generation from specification, where early structural errors cascade across many modules.
SWEeper-Bench~\citep{yao2026sweeperbench} contributes 19 failures from interactive web-application bug discovery and fixing across dual-container (\texttt{product} + \texttt{actor}) topologies, yielding 38 container snapshots.
SWE-Refactor-Bench~\citep{hong2026swerefactor} contributes 15 failures from whole-repository language, build-system, and framework migrations (such as Maven-to-Gradle and Vue-to-React) with strict multi-stage verification.
DeepSWE~\citep{huang2026deepswe} contributes 12 failures from original multi-language feature engineering in mature repositories.
Together, these tasks span 101 container snapshots and three distinct verification paradigms: deterministic test suites, interactive browser verifiers, and three-stage refactoring audits.

\begin{table}[htbp]
\centering
\small
\caption{Composition of SWE-Steer across four source benchmarks, showing underlying natural failures, paired correction tasks, restore-verified Docker snapshots, container topology, and native verifier type.}
\label{tab:inventory}
\setlength{\tabcolsep}{4pt}
\renewcommand{\arraystretch}{1.14}
\begin{tabularx}{\linewidth}{@{}>{\raggedright\arraybackslash}p{0.23\linewidth}ccc>{\raggedright\arraybackslash}p{0.17\linewidth}>{\raggedright\arraybackslash}X@{}}
\toprule
\rowcolor{tablehead}
\textbf{Source benchmark} & \textbf{Failures} & \textbf{Tasks} & \textbf{Snapshots} & \textbf{Topology} & \textbf{Native isolated verifier} \\
\midrule
E2E-SWE~\citep{ding2026e2eswe} & 36 & 72 & 36 & Single (\texttt{main}) & Official repository test suite \\
SWEeper-Bench~\citep{yao2026sweeperbench} & 19 & 38 & 38 & Dual (\texttt{product}+\texttt{actor}) & Browser agentic verifier (target + preservation) \\
SWE-Refactor~\citep{hong2026swerefactor} & 15 & 30 & 15 & Single (\texttt{main}) & 3-stage audit, equivalence \& adversarial verifier \\
DeepSWE~\citep{huang2026deepswe} & 12 & 24 & 12 & Single (\texttt{main}) & Official F2P feature \& P2P regression suite \\
\midrule
\rowcolor{scorebg}
\textbf{Total} & \textbf{82} & \textbf{164} & \textbf{101} & \textbf{63 single / 19 dual} & \textbf{Benchmark-native hidden verifiers} \\
\bottomrule
\end{tabularx}
\end{table}

%% file: sections/construction.tex
\section{Task Construction and Evaluation Protocol}
\label{sec:construction}

\begin{figure}[htbp]
\centering
\includegraphics[width=\textwidth]{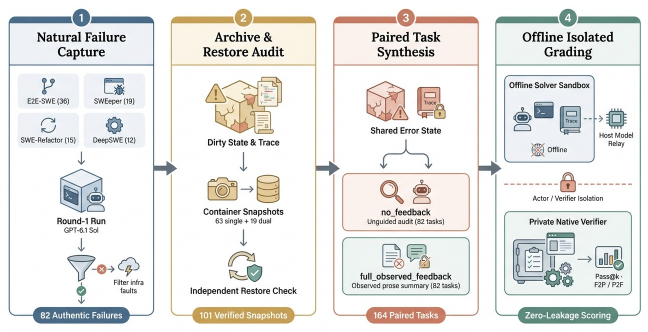}
\caption{SWE-Steer construction and isolated evaluation pipeline.
Natural round-1 failures of \texttt{GPT-6.1 Sol/high} across four long-horizon SWE benchmarks are filtered for infrastructure faults and archived into 101 independently restore-verified Docker snapshots.
Each admitted failure expands into a paired \mbox{\texttt{no\_feedback}} and \texttt{full\_observed\_\allowbreak feedback} handoff evaluated inside an offline solver sandbox separated from hidden native verifiers.}
\label{fig:construction-pipeline}
\end{figure}

Building a trustworthy error-state recovery benchmark requires preserving authentic failures without contaminating them with infrastructure faults, leaked hidden tests, or non-reproducible container states.
As illustrated in Figure~\ref{fig:construction-pipeline}, our four-stage pipeline moves from natural round-1 failure capture to verified environment archival.
It then synthesizes paired handoffs with editorial prose feedback and runs successor agents inside an offline sandbox isolated from official verifiers.

\subsection{Natural Failure Capture and Infrastructure Fault Separation}
\label{sec:capture}

Every task in SWE-Steer begins from an official problem statement and clean container environment drawn from one of the four source benchmarks without cherry-picking for expected model behavior.
We run a single first-round attempt using \texttt{GPT-6.1 Sol} with high reasoning effort inside each official task environment.
Before container cleanup, we preserve the full session transcript, repository edits, untracked files, and official verifier outputs.

A critical quality gate is separating genuine solving failures from operational failures.
Long-horizon containerized evaluations inevitably encounter transient API errors, container image issues, dependency glitches, or verifier timeouts.
We record all infrastructure failures separately with bounded retries and exclude them from benchmark admission.
A failure enters SWE-Steer only when the first-round run completed validly and the official benchmark verifier confirmed an unsatisfied task requirement, yielding \textbf{82} authentic solving failures.

\subsection{Environment Archival and Independent Restore Verification}
\label{sec:archival}

To reproduce each deviated state faithfully, we capture the complete post-failure container filesystem, saved container configuration, and attached volumes before teardown.
Single-container tasks (63 tasks across E2E-SWE, SWE-Refactor-Bench, and DeepSWE) yield one \texttt{main} archive each, while dual-container SWEeper-Bench tasks (19 tasks) yield both \texttt{product} and \texttt{actor} archives, totaling \textbf{101} Docker-import filesystem archives.
Consistent with standard container snapshotting, live in-memory processes and active network sockets are not persisted, and every handoff prompt states this boundary explicitly so successor agents know to restart services when needed.

Before packaging, all 101 archives undergo independent Docker restore verification.
For each archive, an independent check reloads the snapshot into a fresh Docker image, confirms same-attempt bindings between the environment and session trace, and validates workspace identity, file permissions, and continuation entry points.
All 101 archives passed independent restoration checks, and all 164 Harbor task definitions passed native schema validation.

\subsection{Sanitized Reference Traces and Editorial Prose Feedback}
\label{sec:feedback}

Public release copies are anonymized separately from frozen raw evidence so original manifests and hashes remain intact.
Host-specific path prefixes and local output locators are replaced with portable relative paths or neutral placeholders, while repository-relative workspace paths, tool semantics, and diagnostic signals are preserved untouched.
No credentials, private evaluator code, or host identifiers appear in any released trace or task directory.

Designing the \texttt{full\_observed\_\allowbreak feedback} condition requires balancing realistic diagnostic usefulness against strict anti-leakage guarantees.
Raw verifier logs often expose hidden test filenames, exact line numbers, assertion payloads, or redundant stack traces that would turn recovery into trivial patch copying.
Instead, we synthesize an editorial prose summary for each of the 82 underlying failures, totaling 103 thematic symptom paragraphs with a mean length of 68.1 words (range 42--183 words).
Each summary consolidates repeated failures of the same underlying behavior, states observed discrepancies in plain English, preserves qualifications for inconclusive or audit-only observations, and strictly excludes private test source code, hidden file locations, and reference solutions.

\subsection{Offline Execution Sandbox and Benchmark-Native Verifiers}
\label{sec:protocol}

During evaluation, every successor agent runs inside an isolated sandbox with physical network isolation, no host container-daemon access, and zero API credentials inside the solver container.
Model inference traffic passes exclusively through a trusted host relay that enforces endpoint allowlists and injects credentials outside the sandbox.
Every agent operates under a 1M-token context window and a 24-hour per-task timeout across a fresh native session.

Once the successor finishes, post-execution artifacts (the final workspace archive or code patch) are verified and handed off to an independent verifier container invisible to the solver.
Rather than collapsing heterogeneous workflows into a single surrogate metric, SWE-Steer retains all four benchmark-native official verification oracles~\citep{barr2015oracle}: deterministic test suites for E2E-SWE and DeepSWE, a browser-driven agentic verifier (with \texttt{GPT-6 Luna}) for SWEeper-Bench that grades target repair and preservation separately, and a three-stage verifier (with \texttt{GPT-6 Astra}) for SWE-Refactor-Bench combining audit gates, behavioral equivalence checks, and adversarial review.
All judge proxies remain strictly unreachable from the solver sandbox.

%% file: sections/evaluation.tex
\newcommand{\reportplot}[2]{%
  \begin{figure}[!tbp]
    \centering
    \includegraphics[width=\linewidth]{figures/evaluation/#1.pdf}
    \captionsetup{font=small,skip=4pt}
    \caption{#2}\label{fig:#1}
  \end{figure}%
}

\section{Evaluation}
\label{sec:evaluation}

We evaluate \textbf{13 frontier models} on SWE-Steer over four independent attempts under Claude Code (CC), alongside cross-harness sweeps spanning five additional scaffolds (Codex, Antigravity CLI, DeepSeek-Harness, Pi, and OpenCode).
Across all 31 model--harness configurations, our evaluation totals \textbf{13,940 rollouts}, with \textbf{1,490,320 recorded tool calls} profiled across 8,426 primary Claude Code trajectories.

\paragraph{Scoring.}
For each task $t$ among the 164 SWE-Steer tasks, let $c_t \in \{0,\dots,4\}$ denote the number of confirmed passes across four scheduled attempts under its native verifier.
We compute unbiased $\mathrm{Pass@}k$~\citep{chen2021codex} uniformly over all 164 tasks as
\begin{equation}
\mathrm{Pass@}k = 100\,\mathbb{E}_{t}\!\left[1 - \frac{\binom{4-c_t}{k}}{\binom{4}{k}}\right],
\qquad k \in \{1, 2, 3, 4\}.
\label{eq:passk}
\end{equation}
Here $\mathrm{Pass@1}$ equals the mean per-rollout success rate over all scheduled attempts, while $\mathrm{Pass@4}$ equals the fraction of the 164 tasks solved at least once.
For paired correction analysis, we evaluate \mbox{\texttt{no\_feedback}} (\texttt{NF}) and \texttt{full\_observed\_\allowbreak feedback} (\texttt{FF}) across matched epoch pairs and report rescue rate $\mathrm{F2P}/(\mathrm{F2P}+\mathrm{F2F})$ and regression rate $\mathrm{P2F}/(\mathrm{P2P}+\mathrm{P2F})$.
All model reasoning efforts, sandbox limits, scaffold settings, and published official API pricing schedules are detailed in Appendix~\ref{sec:appendix-models}.

\subsection{Main Results with Claude Code}
\label{sec:main-results}

Unguided error-state correction is hard for every frontier model, while observed behavioral feedback delivers large, consistent gains across all 13 models (Table~\ref{tab:main-results}).
Under \mbox{\texttt{no\_feedback}}, pass rates span \textbf{4.9\%} (Hunyuan 4 Flash) to \textbf{38.8\%} (Gemini 4 Neon).
Gemini 4 Neon leads the benchmark with \textbf{52.3\% Pass@1} and \textbf{55.5\% Pass@4}, driven primarily by its commanding 38.8\% unguided recovery rate ($+$19.9\,pp ahead of runner-up GPT-6.2 Astra at 18.9\%).
Adding observed feedback raises every model by \textbf{$+$27.4 to $+$43.8\,pp} (reaching 44.5\%--66.2\%).
GPT-6.2 Astra posts the highest rescue rate (54.8\%), while GPT-6.2 Sol achieves the lowest regression rate (1.8\%, just 1 regression out of 55 unguided passes), contrasting with higher regression in Qwen 4 Max (22.6\%) and MiniMax M4 Latest (22.2\%).

\begin{table}[!htbp]
\centering
\caption{Main SWE-Steer results across all 13 frontier models over four complete attempts under Claude Code (\%).
Overall Pass@1, Pass@4, and source Pass@1 evaluate all 164 tasks (656 scheduled attempts per model); paired \texttt{NF} (\texttt{no\_feedback}), \texttt{FF} (\texttt{full\_observed\_feedback}), rescue (\texttt{Rec.}), and regression (\texttt{Reg.}) are computed over matched pairs.
Bold marks the best score in each column.}
\label{tab:main-results}
\small
\setlength{\tabcolsep}{3.2pt}
\renewcommand{\arraystretch}{1.12}
\begin{tabularx}{\linewidth}{@{}>{\raggedright\arraybackslash}p{0.255\linewidth}*{10}{>{\centering\arraybackslash}X}@{}}
\toprule
\rowcolor{tablehead}
& \multicolumn{2}{c}{\textbf{Overall}} & \multicolumn{4}{c}{\textbf{Paired correction}} & \multicolumn{4}{c}{\textbf{Source Pass@1}} \\
\cmidrule(lr){2-3}\cmidrule(lr){4-7}\cmidrule(l){8-11}
\rowcolor{tablehead}
\textbf{Model} & \textbf{P@1} & \textbf{P@4} & \textbf{NF} & \textbf{FF} & \textbf{Rec.} & \textbf{Reg.} & \textbf{E2E} & \textbf{SWP} & \textbf{DSW} & \textbf{Ref.} \\
\midrule
\modelname{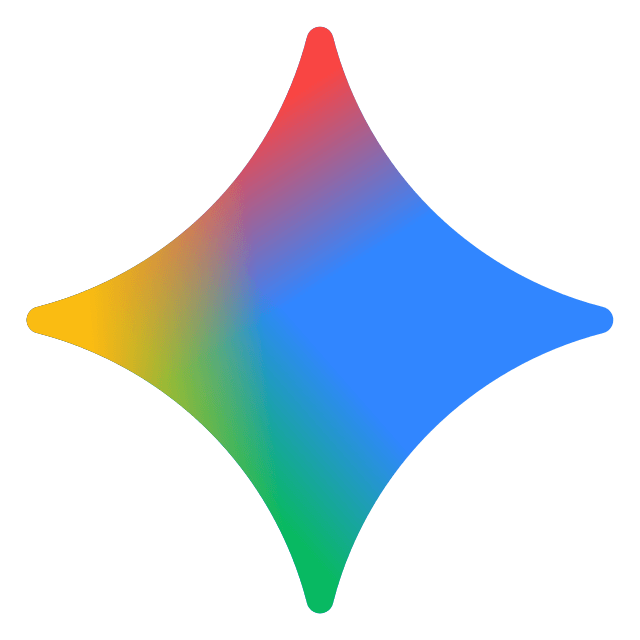}{Gemini 4 Neon} & \best{52.3} & \best{55.5} & \best{38.8} & \best{66.2} & 48.2 & 5.6 & \best{59.0} & \best{71.7} & 62.5 & 3.3 \\
\rowcolor{rowalt}
\modelname{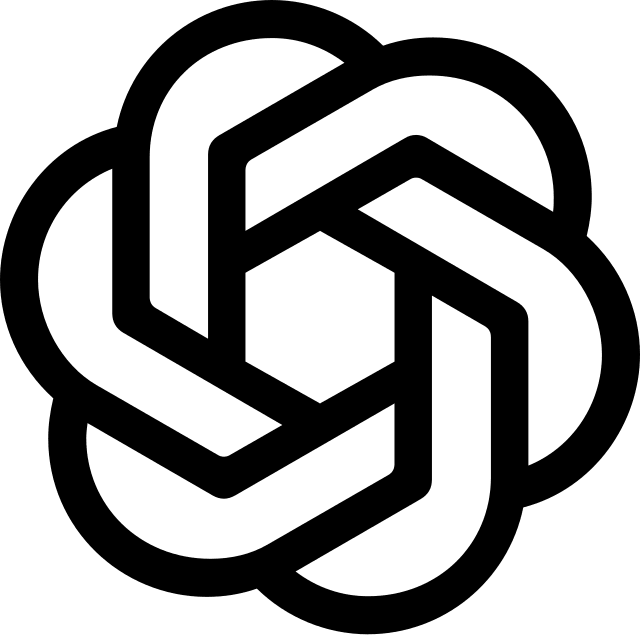}{GPT-6.2 Astra} & 40.7 & 48.2 & 18.9 & 62.7 & \best{54.8} & 3.3 & 46.9 & 50.7 & 49.0 & \best{6.7} \\
\modelname{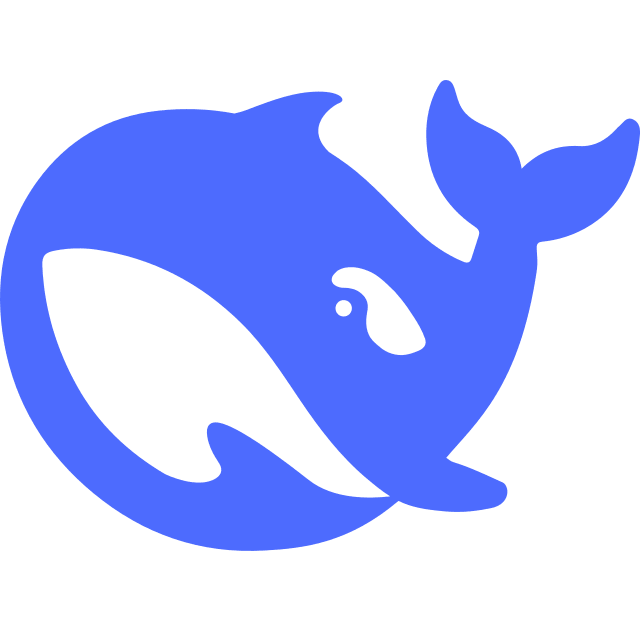}{DeepSeek V4.1-Flash} & 38.0 & 51.8 & 18.3 & 57.6 & 49.6 & 6.7 & 35.8 & 52.0 & \best{66.7} & 2.5 \\
\rowcolor{rowalt}
\modelname{openai}{GPT-6.2 Sol} & 36.6 & 43.3 & 16.8 & 56.4 & 48.0 & \best{1.8} & 38.9 & 54.6 & 42.7 & 3.3 \\
\modelname{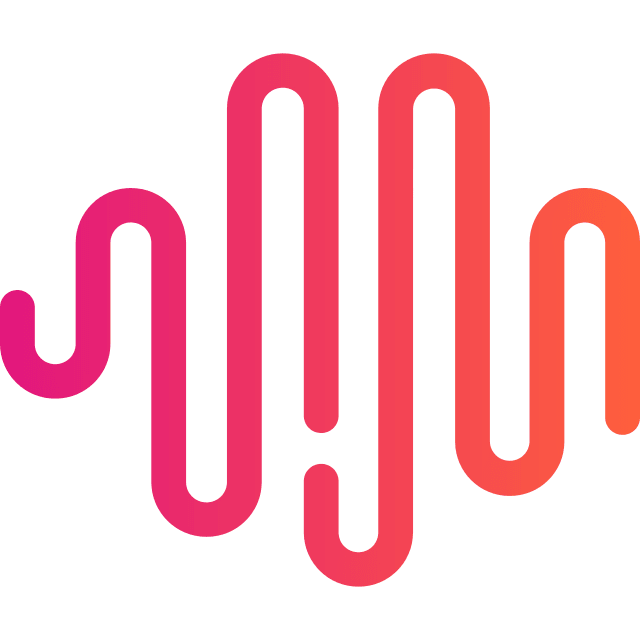}{MiniMax M4 Latest} & 35.8 & 45.7 & 16.5 & 55.2 & 50.7 & 22.2 & 34.7 & 51.3 & 56.2 & 2.5 \\
\rowcolor{rowalt}
\modelname{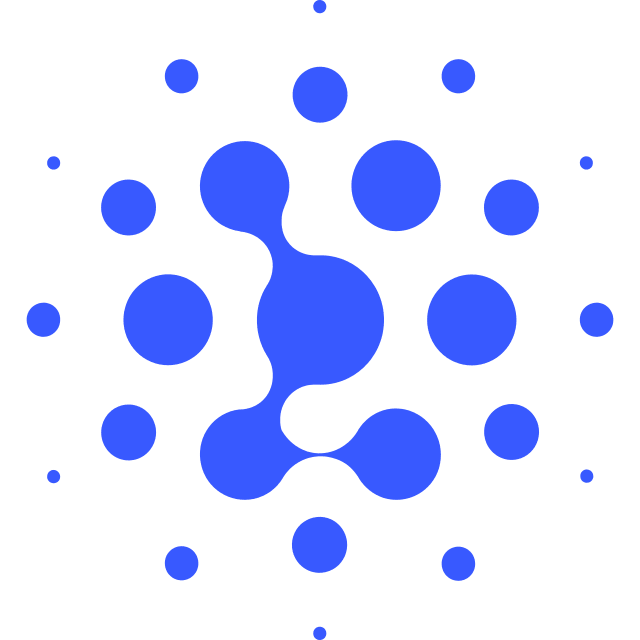}{GLM-5.4} & 33.8 & 43.9 & 13.7 & 54.0 & 48.1 & 8.9 & 35.1 & 50.7 & 45.8 & 0.0 \\
\modelname{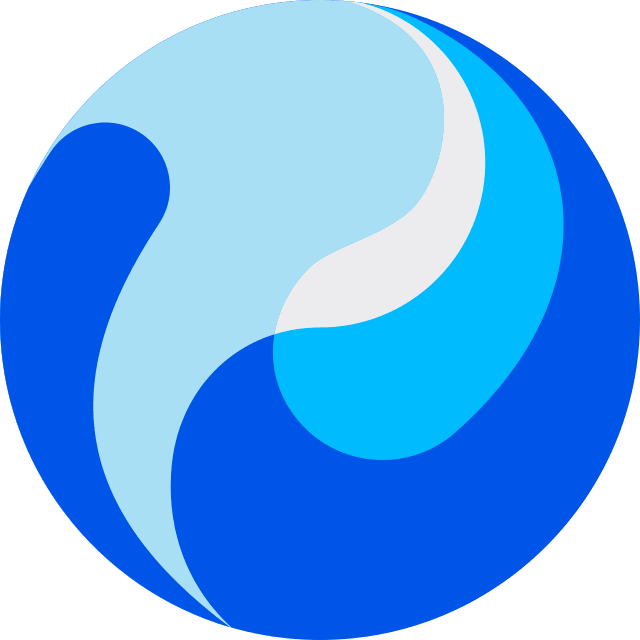}{Hunyuan 4} & 33.4 & 45.7 & 14.0 & 52.7 & 46.8 & 10.9 & 34.7 & 52.0 & 41.7 & 0.0 \\
\rowcolor{rowalt}
\modelname{minimax-color}{MiniMax M3.1 Flash} & 32.2 & 44.5 & 13.4 & 50.9 & 45.1 & 11.4 & 30.6 & 48.0 & 52.1 & 0.0 \\
\modelname{openai}{GPT-6.1 Sol} & 29.3 & 38.4 & 9.5 & 49.1 & 45.5 & 16.1 & 28.1 & 48.7 & 36.5 & 1.7 \\
\rowcolor{rowalt}
\modelname{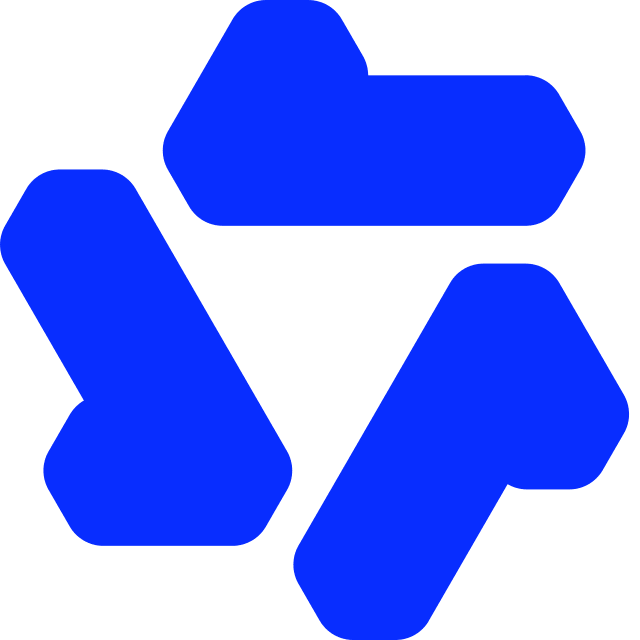}{Qwen 4 Max} & 27.9 & 37.2 & 9.5 & 46.3 & 43.1 & 22.6 & 26.4 & 47.4 & 36.5 & 0.0 \\
\modelname{zhipu-color}{GLM-5.3-Flash} & 26.1 & 36.0 & 7.6 & 44.5 & 40.9 & 12.0 & 23.6 & 45.4 & 35.4 & 0.0 \\
\rowcolor{rowalt}
\modelname{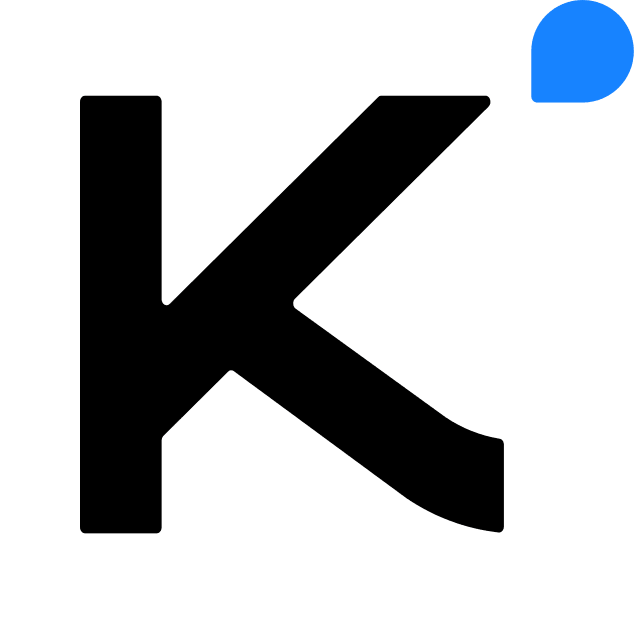}{Kimi K3.1 Pro} & 26.1 & 34.1 & 7.3 & 44.8 & 41.4 & 12.5 & 21.5 & 46.7 & 39.6 & 0.0 \\
\modelname{hunyuan-color}{Hunyuan 4 Flash} & 24.8 & 33.5 & 4.9 & 44.8 & 42.6 & 12.5 & 20.1 & 48.0 & 33.3 & 0.0 \\
\bottomrule
\end{tabularx}
\end{table}

\reportplot{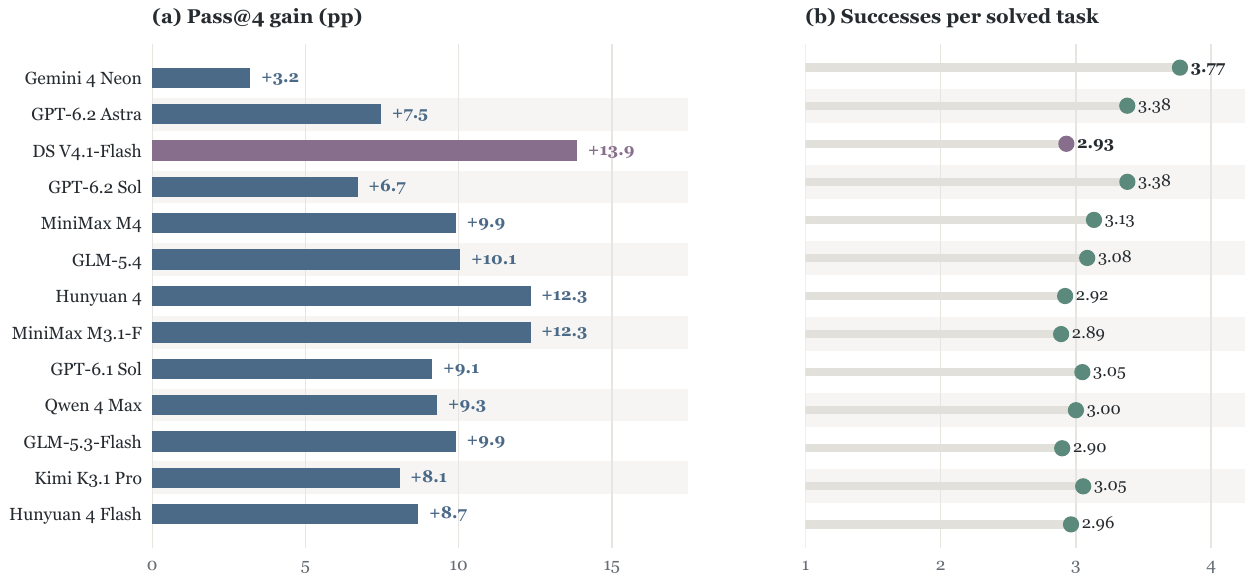}{How four attempts change task coverage across all 13 complete 4-epoch Claude Code models.
Panel (a) shows Pass@4 minus Pass@1 in percentage points.
Panel (b) averages the number of successful attempts over tasks solved at least once (scale 1 to 4).
Purple highlights DeepSeek V4.1-Flash, labeled DS V4.1-Flash in the figures.}

\paragraph{Which models benefit most from additional attempts?}
Multi-attempt sampling separates deterministic auditing from stochastic exploration (Figure~\ref{fig:retry-coverage}).
Gemini 4 Neon gains only $+$3.2\,pp from Pass@1 (52.3\%) to Pass@4 (55.5\%, 91 distinct tasks) because its successes are almost perfectly repeatable: on tasks solved at least once, it succeeds \textbf{3.77 out of 4 times} on average.
GPT-6.2 Astra (3.38/4, $+$7.5\,pp) and GPT-6.2 Sol (3.38/4, $+$6.7\,pp) show similar consistency.
By contrast, DeepSeek V4.1-Flash ranks third on Pass@1 (38.0\%) yet jumps \textbf{$+$13.9\,pp} to second on Pass@4 (51.8\%, 85 tasks, overtaking Astra by $+$3.7\,pp) with 2.93 successes per solved task.
Hunyuan 4 ($+$12.3\,pp, 2.92/4) and MiniMax M3.1 Flash ($+$12.3\,pp, 2.89/4) exhibit comparable exploration headroom.

\reportplot{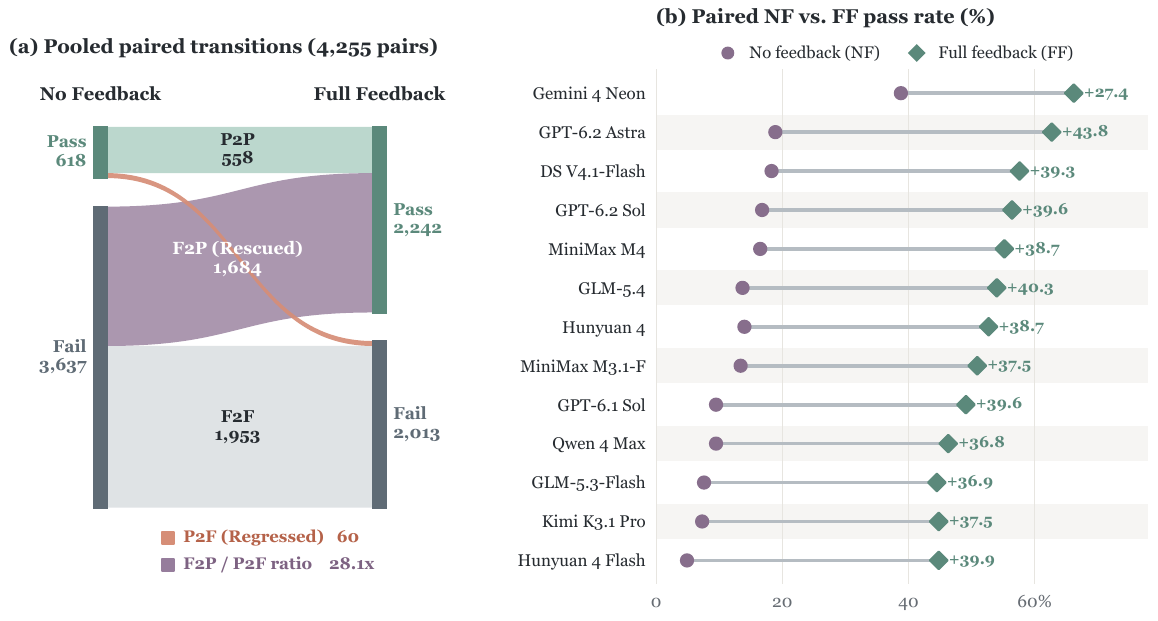}{Paired correction transitions under Claude Code across all 13 models.
Panel (a) pools all 4,255 matched pairs comparing \texttt{no\_feedback} (\texttt{NF}) against \texttt{full\_observed\_feedback} (\texttt{FF}); ribbon widths encode attempt counts.
Panel (b) compares matched \texttt{NF} (circle) and \texttt{FF} (diamond) pass rates per model, annotated with paired gain in percentage points.}

\paragraph{How strongly does observed feedback steer recovery?}
Pooling all 4,255 matched pairs across the 13 models reveals an overwhelmingly asymmetric steering effect (Figure~\ref{fig:steer-flows}): observed feedback rescues \textbf{1,684 unguided failures} (\texttt{F2P}) while regressing only \textbf{60 unguided passes} (\texttt{P2F})---a \textbf{28.1$\times$ rescue-to-regression ratio}.
Because every error state was generated by \texttt{GPT-6.1 Sol/high}, evaluating \texttt{GPT-6.1 Sol} directly tests same-family self-correction: without feedback it recovers only \textbf{9.5\%} of its own failures (31/328 attempts, 9th of 13), yet leaps $+$39.6\,pp to 49.1\% (5.2$\times$) once given observed behavioral feedback.
This gap demonstrates severe same-family self-blindness until an external signal falsifies inherited assumptions.

\subsection{Cross-Harness Analysis}
\label{sec:harness}

\subsubsection{Pass@1 Across Models and Harnesses}

Prior work shows that agent scaffolds and tool interfaces substantially shape repository-level coding performance~\citep{yang2024sweagent,xia2025agentless,wang2025openhands}.
We compare all 13 frontier models under both Claude Code and Codex, plus Gemini 4 Neon and DeepSeek V4.1-Flash under Antigravity CLI (Table~\ref{tab:harness}).

\begin{table}[!tbp]
\centering
\caption{Pass@1 (\%) across harnesses for all 13 models on all 164 SWE-Steer tasks.
Bold marks the highest score for each model; $\Delta$ is the difference from Claude Code in percentage points.
Codex runs use 1 epoch (4 epochs for DeepSeek V4.1-Flash); right columns show median turns and mean tokens.}
\label{tab:harness}
\footnotesize
\definecolor{hCC}{HTML}{C67961}
\definecolor{hCodex}{HTML}{4A6A88}
\definecolor{hAGY}{HTML}{5B897B}
\definecolor{hGrid}{HTML}{E2DFD9}
\definecolor{hAxis}{HTML}{666C73}
\setlength{\tabcolsep}{2.2pt}
\renewcommand{\arraystretch}{0.96}
\setlength{\aboverulesep}{1.1pt}
\setlength{\belowrulesep}{1.1pt}
\setlength{\unitlength}{0.0046\linewidth}
\newcommand{\haxis}{%
  \begin{picture}(62,2)(-1,0)
    \color{hAxis}\sffamily\scriptsize
    \put(0,1){\makebox(0,0){0}}%
    \put(20,1){\makebox(0,0){20}}%
    \put(40,1){\makebox(0,0){40}}%
    \put(60,1){\makebox(0,0){60\%}}%
  \end{picture}}
\newcommand{\hscore}[4]{%
  #1 & #4{#2} & #3 &
  \begin{picture}(62,2)(-1,0)
    \color{hGrid}\linethickness{0.36pt}%
    \multiput(0,-0.6)(20,0){4}{\line(0,1){3.0}}%
    \color{h#1}\linethickness{6.0pt}%
    \put(0,1){\line(1,0){#2}}%
  \end{picture}}
\newcommand{\hmodel}[3]{%
  \raisebox{-#1pt}[0pt][0pt]{\modelname{#2}{#3}}}
\begin{tabular*}{\linewidth}{@{\extracolsep{\fill}}llrr@{\hspace{5pt}}c@{\hspace{5pt}}rr@{}}
\toprule
\rowcolor{tablehead}
\textbf{Model} & \textbf{Harness} & \textbf{Pass@1} & \textbf{$\Delta$ (pp)} & \haxis & \textbf{Turns p50} & \textbf{Mean Tok} \\
\midrule
\hmodel{9.2}{gemini-color}{Gemini 4 Neon} & \hscore{CC}{52.3}{---}{} & 60.0 & 14.25M \\
 & \hscore{Codex}{52.4}{\pos{\(+0.2\)}}{\textbf} & 100.0 & 23.77M \\
 & \hscore{AGY}{51.2}{\negd{\(-1.1\)}}{} & 64.5 & 15.72M \\
\arrayrulecolor{hGrid}\cmidrule[0.35pt]{1-7}\arrayrulecolor{black}
\hmodel{4.5}{openai}{GPT-6.2 Astra} & \hscore{CC}{40.7}{---}{} & 79.0 & 9.23M \\
 & \hscore{Codex}{41.5}{\pos{\(+0.8\)}}{\textbf} & 65.0 & 9.73M \\
\arrayrulecolor{hGrid}\cmidrule[0.35pt]{1-7}\arrayrulecolor{black}
\hmodel{9.2}{deepseek-color}{DeepSeek V4.1-Flash} & \hscore{CC}{38.0}{---}{\textbf} & 141.0 & 34.87M \\
 & \hscore{Codex}{33.8}{\negd{\(-4.1\)}}{} & 441.0 & 145.05M \\
 & \hscore{AGY}{33.1}{\negd{\(-4.9\)}}{} & 297.0 & 74.54M \\
\arrayrulecolor{hGrid}\cmidrule[0.35pt]{1-7}\arrayrulecolor{black}
\hmodel{4.5}{openai}{GPT-6.2 Sol} & \hscore{CC}{36.6}{---}{\textbf} & 82.5 & 13.26M \\
 & \hscore{Codex}{36.6}{\(+0.0\)}{\textbf} & 43.5 & 6.08M \\
\arrayrulecolor{hGrid}\cmidrule[0.35pt]{1-7}\arrayrulecolor{black}
\hmodel{4.5}{minimax-color}{MiniMax M4 Latest} & \hscore{CC}{35.8}{---}{\textbf} & 101.0 & 19.24M \\
 & \hscore{Codex}{31.7}{\negd{\(-4.1\)}}{} & 87.0 & 24.15M \\
\arrayrulecolor{hGrid}\cmidrule[0.35pt]{1-7}\arrayrulecolor{black}
\hmodel{4.5}{zhipu-color}{GLM-5.4} & \hscore{CC}{33.8}{---}{\textbf} & 137.0 & 22.11M \\
 & \hscore{Codex}{28.0}{\negd{\(-5.8\)}}{} & 66.0 & 18.37M \\
\arrayrulecolor{hGrid}\cmidrule[0.35pt]{1-7}\arrayrulecolor{black}
\hmodel{4.5}{hunyuan-color}{Hunyuan 4} & \hscore{CC}{33.4}{---}{\textbf} & 111.5 & 17.46M \\
 & \hscore{Codex}{32.3}{\negd{\(-1.1\)}}{} & 85.0 & 12.41M \\
\arrayrulecolor{hGrid}\cmidrule[0.35pt]{1-7}\arrayrulecolor{black}
\hmodel{4.5}{minimax-color}{MiniMax M3.1 Flash} & \hscore{CC}{32.2}{---}{\textbf} & 147.0 & 31.73M \\
 & \hscore{Codex}{31.1}{\negd{\(-1.1\)}}{} & 184.0 & 52.61M \\
\arrayrulecolor{hGrid}\cmidrule[0.35pt]{1-7}\arrayrulecolor{black}
\hmodel{4.5}{openai}{GPT-6.1 Sol} & \hscore{CC}{29.3}{---}{} & 109.0 & 17.28M \\
 & \hscore{Codex}{34.8}{\pos{\(+5.5\)}}{\textbf} & 31.0 & 5.00M \\
\arrayrulecolor{hGrid}\cmidrule[0.35pt]{1-7}\arrayrulecolor{black}
\hmodel{4.5}{qwen-color}{Qwen 4 Max} & \hscore{CC}{27.9}{---}{} & 76.0 & 11.87M \\
 & \hscore{Codex}{31.1}{\pos{\(+3.2\)}}{\textbf} & 71.0 & 13.18M \\
\arrayrulecolor{hGrid}\cmidrule[0.35pt]{1-7}\arrayrulecolor{black}
\hmodel{4.5}{zhipu-color}{GLM-5.3-Flash} & \hscore{CC}{26.1}{---}{\textbf} & 119.0 & 23.04M \\
 & \hscore{Codex}{18.9}{\negd{\(-7.2\)}}{} & 66.5 & 13.72M \\
\arrayrulecolor{hGrid}\cmidrule[0.35pt]{1-7}\arrayrulecolor{black}
\hmodel{4.5}{kimi-color}{Kimi K3.1 Pro} & \hscore{CC}{26.1}{---}{\textbf} & 59.0 & 10.98M \\
 & \hscore{Codex}{22.0}{\negd{\(-4.1\)}}{} & 66.0 & 19.07M \\
\arrayrulecolor{hGrid}\cmidrule[0.35pt]{1-7}\arrayrulecolor{black}
\hmodel{4.5}{hunyuan-color}{Hunyuan 4 Flash} & \hscore{CC}{24.8}{---}{} & 79.5 & 9.24M \\
 & \hscore{Codex}{28.0}{\pos{\(+3.2\)}}{\textbf} & 80.0 & 10.30M \\
\bottomrule
\end{tabular*}
\end{table}

Top-tier model ranking is preserved across harnesses, while model--scaffold affinity drives sharp shifts in accuracy, compute, and regression.
Gemini 4 Neon leads on Claude Code (52.3\%), Codex (52.4\%), and Antigravity CLI (51.2\%), followed by GPT-6.2 Astra (40.7\% CC, 41.5\% Codex).
Under Codex, all three GPT-6.x models---alongside Qwen 4 Max ($+$3.2\,pp to 31.1\%) and Hunyuan 4 Flash ($+$3.2\,pp to 28.0\%)---achieve literally \textbf{0.0\% feedback regression}; \texttt{GPT-6.1 Sol} gains $+$5.5\,pp (29.3\% to 34.8\%) while cutting mean token consumption 3.5$\times$ (17.28M down to 5.00M, median 31 turns), and \texttt{GPT-6.2 Sol} halves its tokens (13.26M to 6.08M).
Conversely, seven models favor Claude Code: GLM-5.3-Flash ($-$7.2\,pp) and GLM-5.4 ($-$5.8\,pp) stop earlier under Codex (66--66.5 median turns versus 119--137 under CC) with steep score drops, whereas DeepSeek V4.1-Flash drops $-$4.1\,pp while expanding to 441 median turns and 145.05M mean tokens under Codex (and 297 turns / 74.54M tokens under Antigravity CLI), and MiniMax M3.1 Flash grows to 52.61M tokens.
Meanwhile, native Antigravity CLI raises Gemini 4 Neon's cache hit rate from 84.5\% to 93.5\%, cutting observed official API cost per task by \textbf{28.5\%} (\$11.03 down to \$7.88).

\subsubsection{DeepSeek V4.1-Flash Across Six Harnesses}

Holding the model fixed at DeepSeek V4.1-Flash across four full attempts per scaffold (3,936 rollouts), Pass@1 spans a bounded 7.6\,pp range from OpenCode (30.3\%) to Claude Code (38.0\%, Table~\ref{tab:ds-harness}), yet compute and dollar cost swing by an order of magnitude across harnesses.
OpenCode achieves the lowest cost (\$0.30 per task, \$1.08 per success, 95 median turns) and 0.0\% feedback regression, whereas Claude Code delivers the highest accuracy (38.0\% Pass@1, 51.8\% Pass@4) at \$0.53 per task (\$1.47 per success)---6.6$\times$ cheaper per success than Codex (\$9.64) and 3.2$\times$ cheaper than Antigravity CLI (\$4.69), both of which suffer long looping trajectories (297--441 median turns, 74.54M--145.05M mean tokens).

\begin{table}[!htbp]
\centering
\caption{\modelname{deepseek-color}{DeepSeek V4.1-Flash} across six agent harnesses on all 164 SWE-Steer tasks (4 epochs, 656 attempts each).
Pass@1, paired \texttt{NF} (\texttt{no\_feedback}), \texttt{FF} (\texttt{full\_observed\_feedback}), and regression (\texttt{Reg.}) are in \%; right columns report median turns, mean tokens per task, observed solver API spend per task (USD), and USD per passing attempt.
Bold marks the best value in each column.}
\label{tab:ds-harness}
\small
\setlength{\tabcolsep}{2.8pt}
\renewcommand{\arraystretch}{1.12}
\begin{tabularx}{\linewidth}{@{}>{\raggedright\arraybackslash}p{0.275\linewidth}*{8}{>{\centering\arraybackslash}X}@{}}
\toprule
\rowcolor{tablehead}
\textbf{Harness} & \textbf{P@1} & \textbf{NF} & \textbf{FF} & \textbf{Reg.} & \textbf{Turns p50} & \textbf{Mean Tok} & \textbf{Obs. \$} & \textbf{\$/Pass} \\
\midrule
Claude Code & \best{38.0} & \best{18.3} & \best{57.6} & 6.7 & 141.0 & 34.87M & \$0.53 & \$1.47 \\
\rowcolor{rowalt}
Codex & 33.8 & 17.8 & 53.7 & 13.7 & 441.0 & 145.05M & \$3.29 & \$9.64 \\
Antigravity CLI & 33.1 & 17.0 & 52.4 & 5.7 & 297.0 & 74.54M & \$1.58 & \$4.69 \\
\rowcolor{rowalt}
DeepSeek-Harness & 33.1 & 14.0 & 53.0 & 6.7 & 179.0 & 44.49M & \$0.65 & \$2.17 \\
Pi & 32.6 & 14.6 & 51.9 & 8.7 & 103.5 & 25.29M & \$0.37 & \$1.23 \\
\rowcolor{rowalt}
OpenCode & 30.3 & 12.1 & 49.8 & \best{0.0} & \best{95.0} & \best{19.52M} & \best{\$0.30} & \best{\$1.08} \\
\bottomrule
\end{tabularx}
\end{table}

\subsection{Efficiency and Inference Cost Analysis}
\label{sec:efficiency}

\subsubsection{Token Use and Distributions}

Token efficiency and dollar cost diverge sharply across all 14 primary configurations.
Measured by mean total tokens per task (counting cached input each time it is read), only two systems lie on the non-dominated Pareto frontier (Figure~\ref{fig:pareto-tokens}): \textbf{GPT-6.2 Astra} (9.23M mean tokens/task, 40.7\% Pass@1) and \textbf{Gemini 4 Neon CC} (14.25M, 52.3\%).
Hunyuan 4 Flash matches Astra's lean token footprint (9.24M) at 24.8\%, whereas DeepSeek V4.1-Flash (34.87M) and MiniMax M3.1 Flash (31.73M) consume 3.4$\times$--3.8$\times$ more tokens per task.

\reportplot{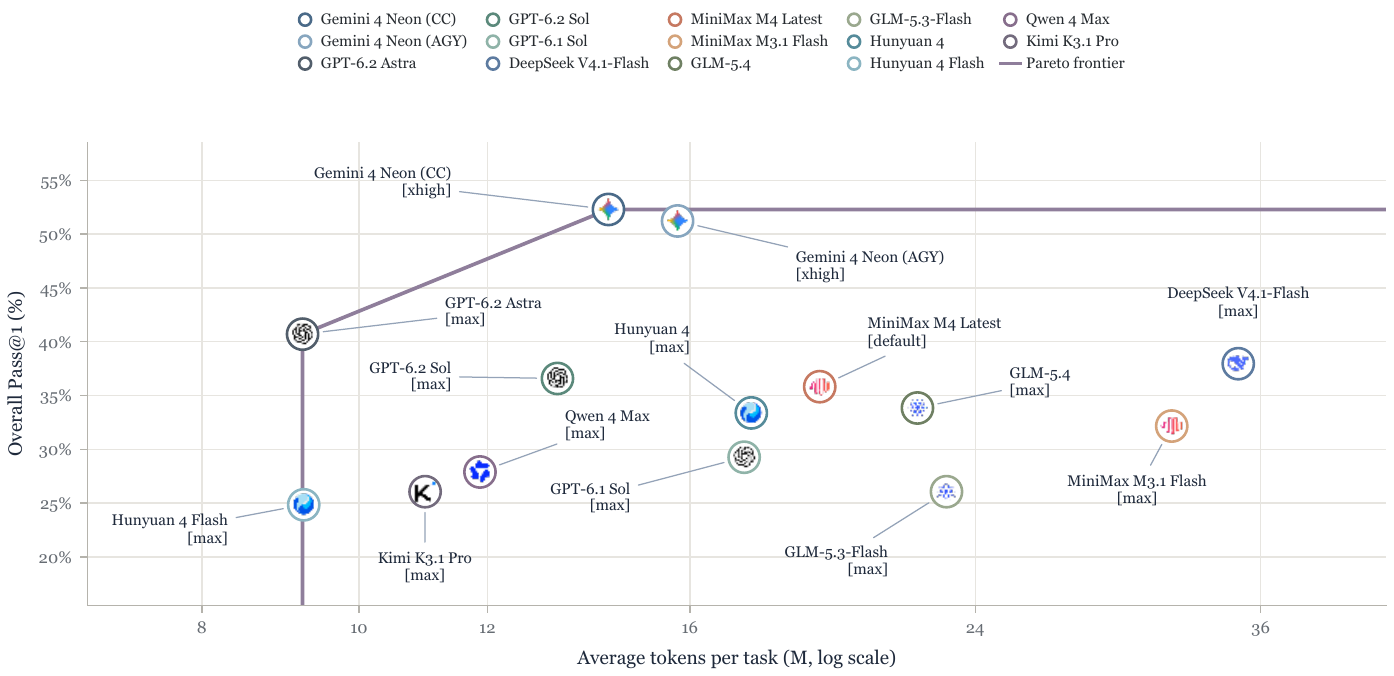}{Overall Pass@1 versus average token consumption per task (M, log scale) across all 14 primary configurations.
Mean per-task tokens aggregate uncached input, cached input, and output across all 164 tasks.
The Pareto frontier connects GPT-6.2 Astra (9.23M, 40.7\%) and Gemini 4 Neon CC (14.25M, 52.3\%).}

\reportplot{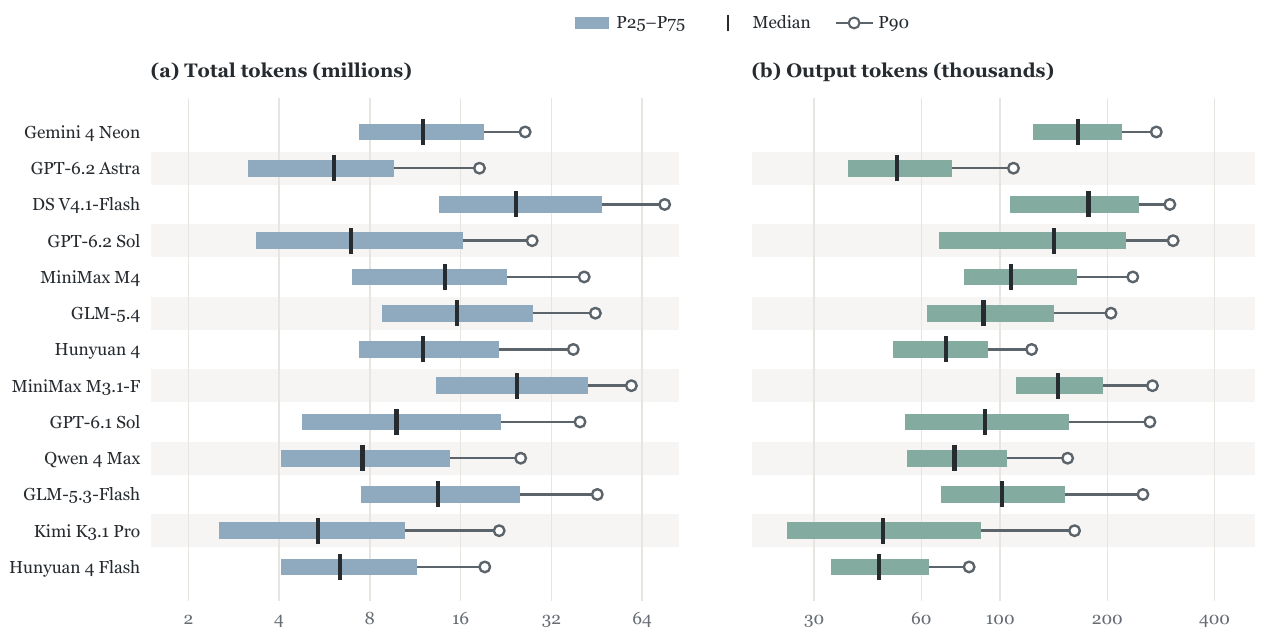}{Token distributions for Claude Code attempts across all 13 models.
Bars span the middle half (P25--P75), vertical ticks mark medians, and hollow circles show the 90th percentile (P90).
Both horizontal axes are logarithmic.}

Heavy right tails explain why mean token budgets substantially exceed medians (Figure~\ref{fig:token-quantiles}).
For DeepSeek V4.1-Flash, the 90th percentile reaches \textbf{76.0M total tokens} (3.1$\times$ its 24.5M median) and 300k output tokens.
GPT-6.2 Sol (6.9M median to 27.6M P90, 4.0$\times$) and Kimi K3.1 Pro (5.4M to 21.5M, 4.0$\times$) show even steeper tail skew, whereas Gemini 4 Neon maintains the tightest tail ratio at 2.2$\times$ (12.0M median to 26.2M P90).

\subsubsection{Resource Use by Outcome and Feedback}

Unsuccessful trajectories consume far more compute than passing trajectories, and observed feedback eliminates a large ``blind wandering tax'' (Figure~\ref{fig:resource-outcomes} and Table~\ref{tab:efficiency}).
Across every single model, failed attempts use \textbf{1.34$\times$ to 2.39$\times$ more median tokens} and substantially more turns than passing attempts (for example, 33.3M versus 13.9M tokens and 160 versus 109 turns for DeepSeek V4.1-Flash; 9.8M versus 4.2M tokens for GPT-6.2 Sol).
Supplying the 68-word observed feedback summary simultaneously raises pass rates and cuts median token usage by \textbf{57.5\%} for GPT-6.2 Sol (10.5M to 4.5M), \textbf{56.7\%} for Kimi K3.1 Pro, \textbf{51.9\%} for GPT-6.1 Sol, \textbf{50.4\%} for GPT-6.2 Astra, \textbf{45.4\%} for Hunyuan 4, and \textbf{40.8\%} for DeepSeek V4.1-Flash.
Gemini 4 Neon is the sole outlier: it maintains a disciplined 60 versus 59 median turns across \texttt{NF} and \texttt{FF} (12.7M versus 11.0M tokens), avoiding aimless thrashing even without hints.

\reportplot{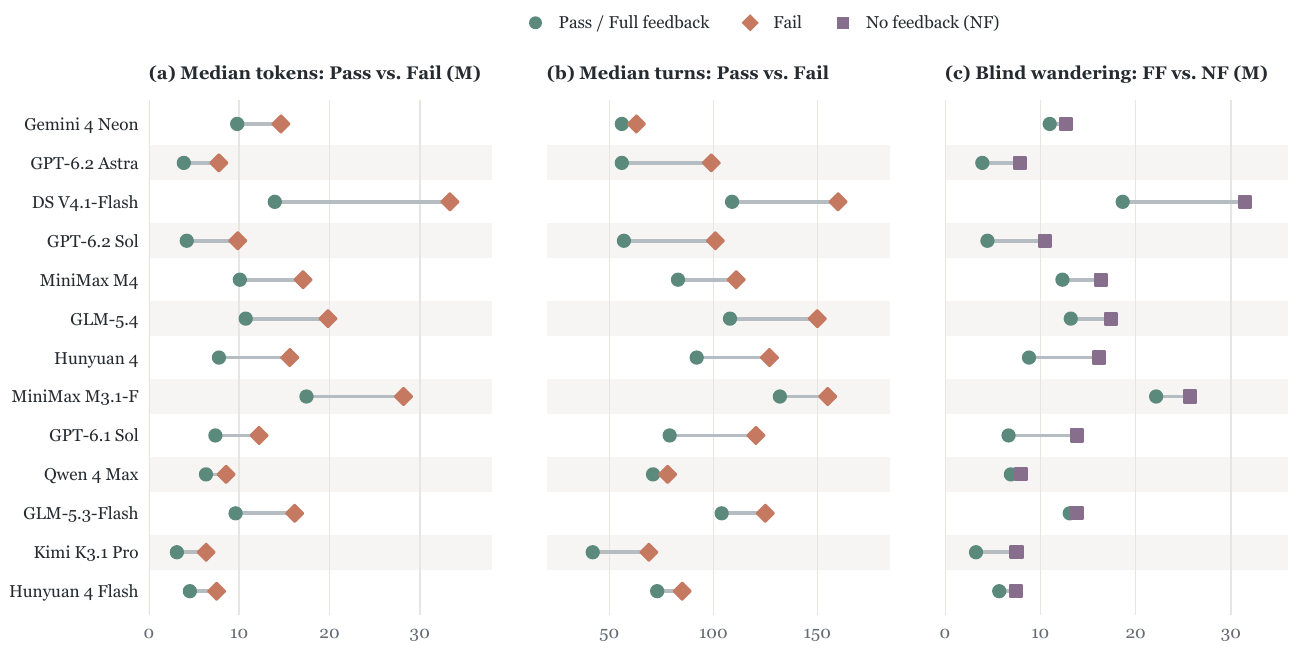}{Resource use by outcome and feedback condition under Claude Code across all 13 models.
Panels (a) and (b) compare median total tokens and median turns on passing (teal circle) versus failing (terracotta diamond) trajectories.
Panel (c) compares median total tokens under \texttt{full\_observed\_feedback} (teal circle) versus \texttt{no\_feedback} (purple square), visualizing the blind wandering tax.}

\begin{table}[!htbp]
\centering
\caption{Efficiency, prompt-cache economics, and blind wandering tax across all 14 primary configurations.
Observed cost and theoretical 100\%-cache floor report official solver API spend per task (USD).
\texttt{NF}$\to$\texttt{FF} (\texttt{no\_feedback} to \texttt{full\_observed\_feedback}) shows median token reduction from adding observed feedback; Fail/Pass reports the ratio of median tokens on failed versus passing trajectories.}
\label{tab:efficiency}
\small
\setlength{\tabcolsep}{2.2pt}
\renewcommand{\arraystretch}{1.11}
\begin{tabularx}{\linewidth}{@{}>{\raggedright\arraybackslash}p{0.265\linewidth}*{8}{>{\centering\arraybackslash}X}@{}}
\toprule
\rowcolor{tablehead}
\textbf{Model / Config} & \textbf{Mean Tok} & \textbf{Cache Hit} & \textbf{Obs. \$} & \textbf{C100 \$} & \textbf{Save} & \textbf{\$/Pass} & \textbf{NF$\to$FF Tok} & \textbf{Fail/Pass} \\
\midrule
\modelname{gemini-color}{Gemini 4 Neon (CC)} & 14.25M & 84.5\% & \$11.03 & \$4.83 & 56.2\% & \$21.00 & $-$13.5\% & 1.50$\times$ \\
\rowcolor{rowalt}
\modelname{gemini-color}{Gemini 4 Neon (AGY)} & 15.72M & 93.5\% & \$7.88 & \$5.00 & 36.6\% & \$15.39 & $-$13.2\% & 1.34$\times$ \\
\modelname{openai}{GPT-6.2 Astra} & \best{9.23M} & 91.9\% & \$13.04 & \$6.47 & 50.4\% & \$31.84 & $-$50.4\% & 2.01$\times$ \\
\rowcolor{rowalt}
\modelname{deepseek-color}{DeepSeek V4.1-Flash} & 34.87M & 99.0\% & \$0.53 & \$0.43 & 18.5\% & \$1.47 & $-$40.8\% & 2.39$\times$ \\
\modelname{openai}{GPT-6.2 Sol} & 13.26M & 88.5\% & \$6.96 & \$3.21 & 53.9\% & \$19.18 & \best{$-$57.5\%} & 2.35$\times$ \\
\rowcolor{rowalt}
\modelname{minimax-color}{MiniMax M4 Latest} & 19.24M & \best{99.2\%} & \$1.48 & \$1.36 & 7.6\% & \$4.12 & $-$24.8\% & 1.70$\times$ \\
\modelname{zhipu-color}{GLM-5.4} & 22.11M & 99.0\% & \$6.47 & \$6.22 & 3.9\% & \$19.13 & $-$24.3\% & 1.85$\times$ \\
\rowcolor{rowalt}
\modelname{hunyuan-color}{Hunyuan 4} & 17.46M & 95.6\% & \$1.53 & \$0.92 & 39.9\% & \$4.58 & $-$45.4\% & 2.01$\times$ \\
\modelname{minimax-color}{MiniMax M3.1 Flash} & 31.73M & 98.8\% & \$0.62 & \$0.57 & 8.3\% & \$1.95 & $-$13.7\% & 1.62$\times$ \\
\rowcolor{rowalt}
\modelname{openai}{GPT-6.1 Sol} & 17.28M & 93.0\% & \$7.07 & \$3.66 & 48.3\% & \$24.25 & $-$51.9\% & 1.66$\times$ \\
\modelname{qwen-color}{Qwen 4 Max} & 11.87M & 98.6\% & \$1.52 & \$1.28 & 15.8\% & \$5.45 & $-$13.6\% & 1.35$\times$ \\
\rowcolor{rowalt}
\modelname{zhipu-color}{GLM-5.3-Flash} & 23.04M & 98.9\% & \$0.78 & \$0.75 & 3.8\% & \$3.01 & $-$5.5\% & 1.68$\times$ \\
\modelname{kimi-color}{Kimi K3.1 Pro} & 10.98M & 94.5\% & \$3.98 & \$2.90 & 27.2\% & \$15.42 & $-$56.7\% & 2.05$\times$ \\
\rowcolor{rowalt}
\modelname{hunyuan-color}{Hunyuan 4 Flash} & 9.24M & 96.7\% & \best{\$0.13} & \best{\$0.11} & 14.8\% & \best{\$0.50} & $-$23.4\% & 1.65$\times$ \\
\bottomrule
\end{tabularx}
\end{table}

\subsubsection{Inference Cost and Caching Sensitivity}

Pricing each attempt at published official international standard API rates (excluding verifier judge costs; Table~\ref{tab:pricing}) inverts the token frontier into a four-point cost envelope (Figure~\ref{fig:pareto-cost}).
\textbf{Hunyuan 4 Flash} anchors the ultra-low-cost frontier at \textbf{\$0.13 per task} (\$0.50 per success, 24.8\% Pass@1).
Despite consuming the most tokens overall, \textbf{DeepSeek V4.1-Flash} leaps from rightmost on tokens to anchor the mid-tier cost frontier at \textbf{\$0.53 per task} (\$1.47 per success; \$0.26/task off-peak), achieving 38.0\% Pass@1 and 51.8\% Pass@4 at roughly 14$\times$ lower cost per success than Gemini 4 Neon CC (\$21.00) and 22$\times$ lower than GPT-6.2 Astra (\$31.84).
\textbf{Gemini 4 Neon AGY} (\$7.88, 51.2\%) and \textbf{Gemini 4 Neon CC} (\$11.03, 52.3\%) complete the upper accuracy frontier, dominating GPT-6.2 Astra (\$13.04) in dollar terms.

\reportplot{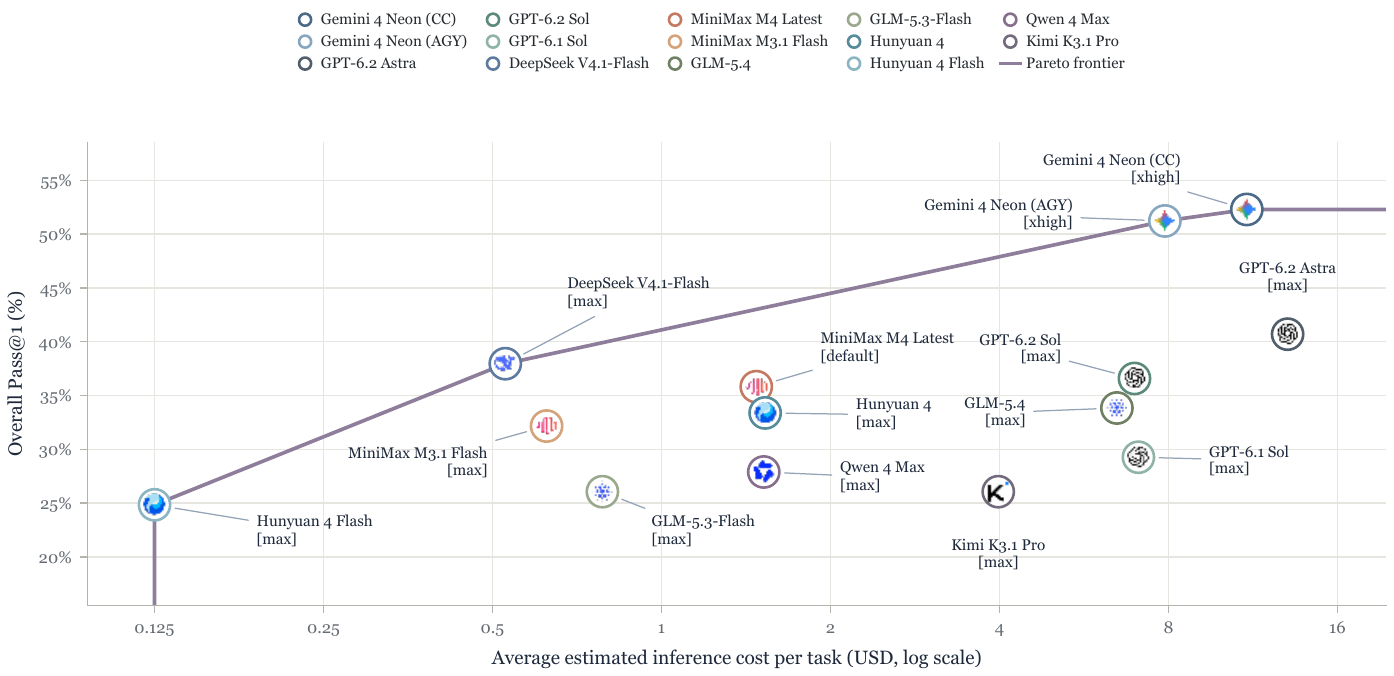}{Overall Pass@1 versus average estimated inference cost per task (USD, log scale) across all 14 primary configurations.
Costs compute pure solver spend from recorded token counts and official provider list prices (Table~\ref{tab:pricing}).
The Pareto frontier connects Hunyuan 4 Flash (\$0.13), DeepSeek V4.1-Flash (\$0.53), Gemini 4 Neon AGY (\$7.88), and Gemini 4 Neon CC (\$11.03).}

\reportplot{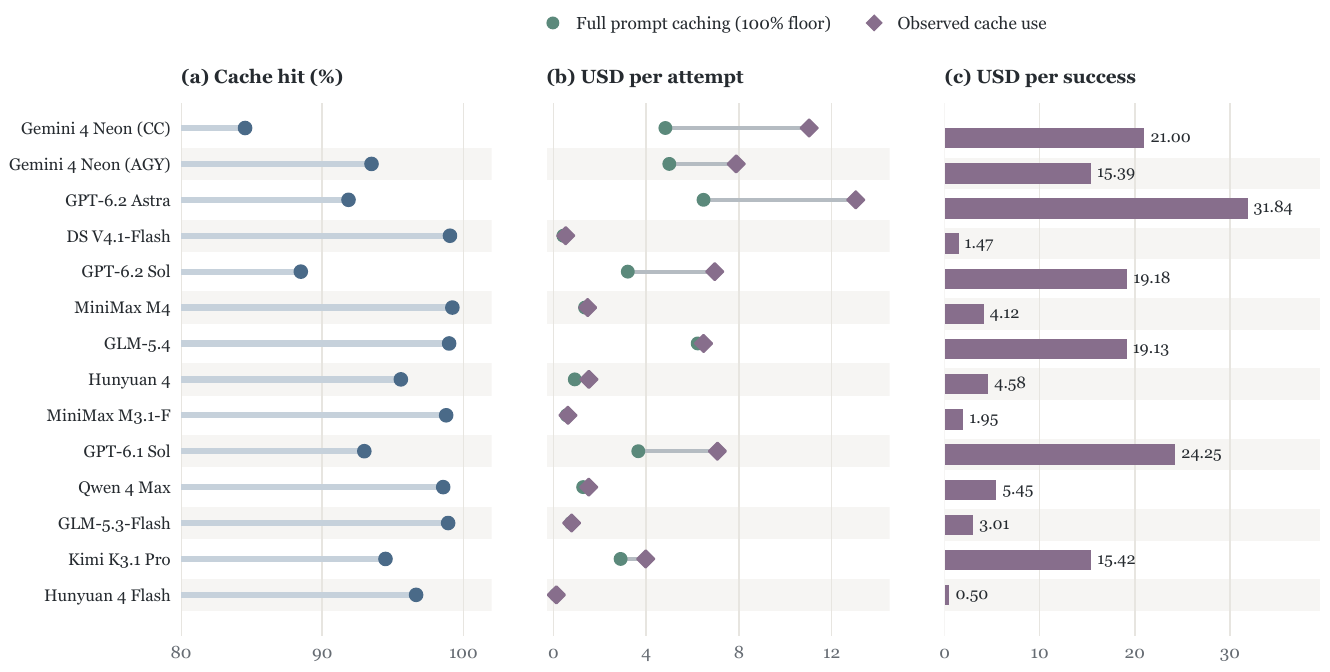}{Prompt-cache economics across all 14 primary configurations.
Panel (a) shows observed prompt-cache hit rates (\%).
Panel (b) compares theoretical 100\%-cached prompt pricing (teal circle) against observed cache use (purple diamond).
Panel (c) allocates total observed solver spend across passing attempts (USD per success).}

\paragraph{Sensitivity to prompt caching.}
Because long-horizon error recovery replays growing contexts over 60--150 turns, prompt-cache hit rate dominates inference bills (Figure~\ref{fig:cache-pricing}).
Models hitting 98.6\%--99.2\% cache reads (MiniMax M4, DeepSeek V4.1-Flash, GLM-5.4, GLM-5.3-Flash, MiniMax M3.1 Flash, Qwen 4 Max) already sit within 3.8\%--18.5\% of their theoretical 100\%-cache floor.
By contrast, lower hit rates on Gemini 4 Neon CC (84.5\%), GPT-6.2 Sol (88.5\%), GPT-6.2 Astra (91.9\%), and GPT-6.1 Sol (93.0\%) inflate observed bills by roughly 2$\times$ relative to full caching (48.3\%--56.2\% potential savings).
Moving Gemini 4 Neon from Claude Code to native Antigravity CLI captures half of that gap immediately (\$11.03 down to \$7.88, approaching its \$5.00 floor).

\subsection{Model Behavior Analysis}
\label{sec:behavior}

\subsubsection{Tool Selection and Shell Habits}

We analyze 1,490,320 fine-grained tool calls across 8,426 recorded Claude Code trajectories spanning all 13 models (Figure~\ref{fig:tool-composition}).
The 13 models separate into four distinct correction engineering styles:
(1) \textbf{Deep Auditor} (Gemini 4 Neon): highest \texttt{Read} (39.3\%) and \texttt{Plan} (4.4\%) share, deepest per-turn reasoning (1,969 tokens/turn), and leanest calls per run (118.7);
(2) \textbf{Surgical Patchers} (GPT-6.2 Astra, GPT-6.2 Sol, GPT-6.1 Sol): highest in-place \texttt{Modify} (19.7\%--24.4\%, with 93.0\%--96.4\% of file edits modifying rather than creating files), driving minimal feedback regression (1.8\%--3.3\%);
(3) \textbf{Search-Heavy Explorers} (GLM-5.4, Hunyuan 4, Qwen 4 Max, GLM-5.3-Flash, Kimi K3.1 Pro, Hunyuan 4 Flash): heavy \texttt{Find} (19.2\%--23.3\%) paired with low \texttt{Modify} (9.9\%--14.1\%);
and (4) \textbf{Bash-Heavy Rewriters} (DeepSeek V4.1-Flash, MiniMax M4, MiniMax M3.1 Flash): routing 30.4\%--33.2\% of all calls through raw shell commands with aggressive testing (18.3\% \texttt{Build/test} for DeepSeek).

\reportplot{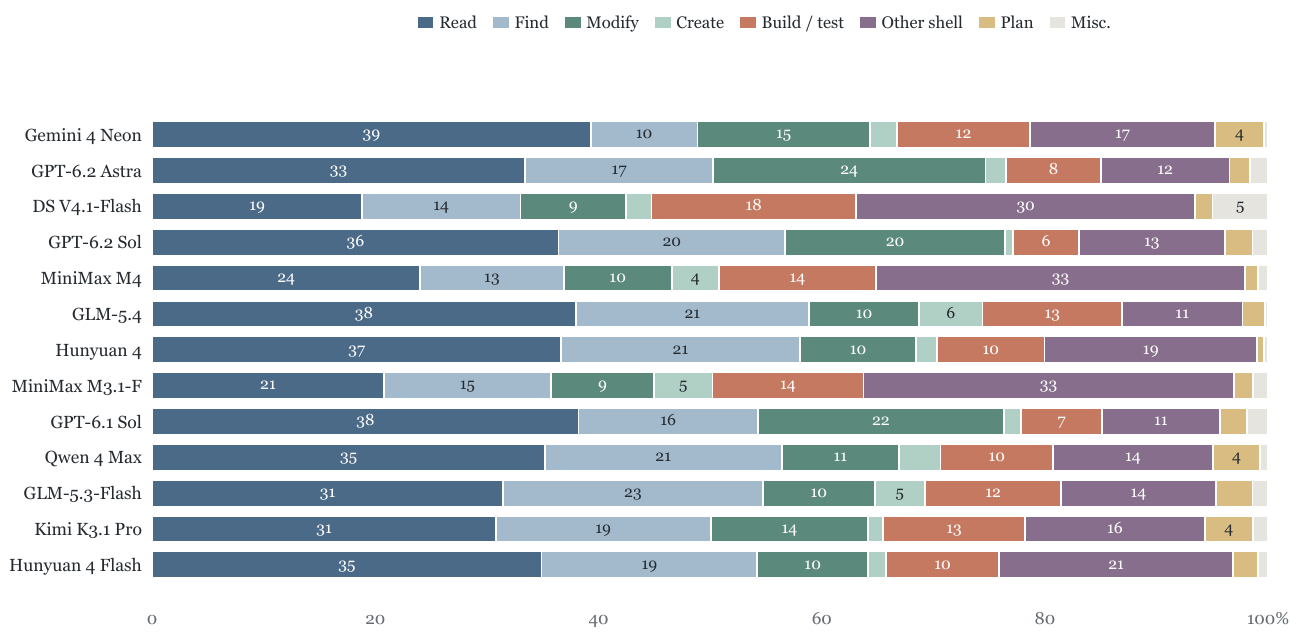}{Tool calls by operation across all 13 models under Claude Code (1,490,320 calls).
Each horizontal bar sums to 100\%; integer labels mark shares where space permits.}

\reportplot{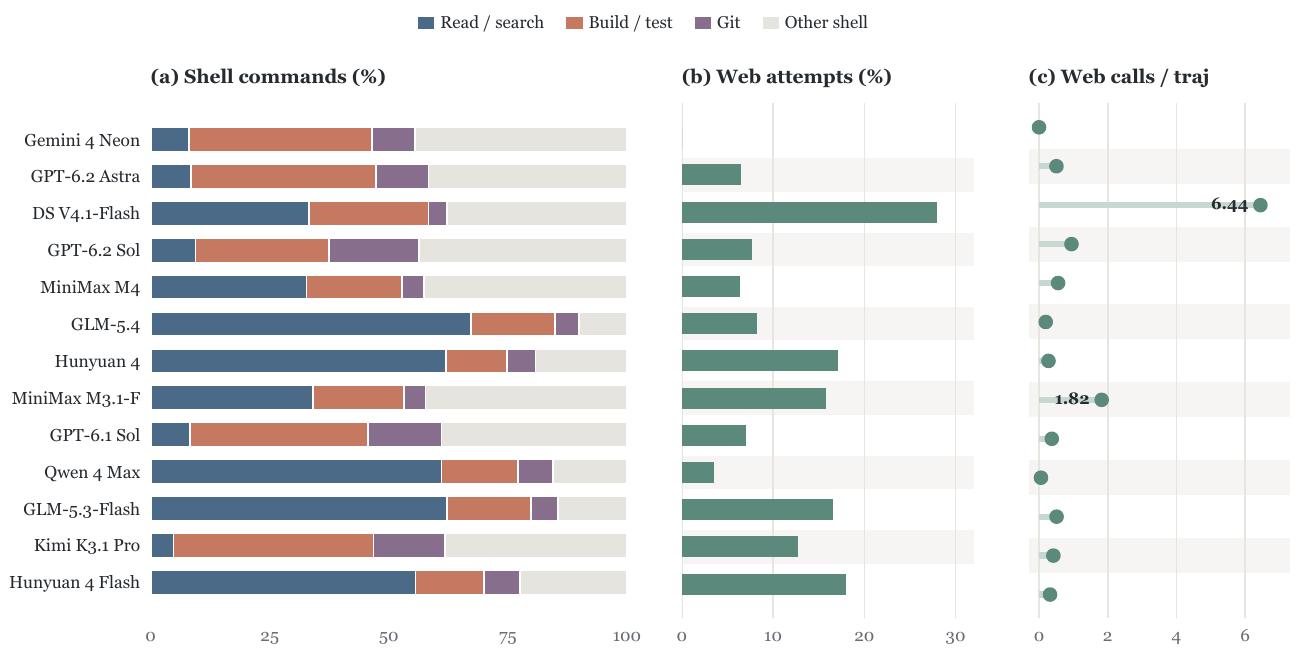}{Shell command taxonomy and attempted web access inside offline containers.
Panel (a) classifies shell calls alone into file read/search, build/test, git, and other commands.
Panels (b) and (c) report the fraction of trajectories invoking \texttt{WebSearch}/\texttt{WebFetch} and the mean number of web calls per recorded trajectory.}

\paragraph{Shell habits and offline web requests.}
Dissecting raw shell commands uncovers a stark divide hidden by top-level tool counts (Figure~\ref{fig:shell-web}a).
GLM-5.4 (67.2\%), GLM-5.3-Flash (62.2\%), Hunyuan 4 (62.0\%), Qwen 4 Max (61.0\%), and Hunyuan 4 Flash (55.6\%) devote over half of their shell invocations to raw \texttt{grep}/\texttt{find}/\texttt{ls}/\texttt{cat} file inspection, whereas Kimi K3.1 Pro (4.8\%), Gemini 4 Neon (8.1\%), and all three GPT-6.x models (8.3\%--9.4\%) rarely read via Bash and instead allocate 28\%--42\% of shell calls to builds/tests and 9\%--19\% to \texttt{git} inspection.
Meanwhile, despite physical network isolation, \textbf{12 of 13 models} repeatedly attempt web lookups (Figure~\ref{fig:shell-web}b--c): DeepSeek V4.1-Flash averages \textbf{6.44 invalid web calls per trajectory} (3,859 calls across 28.0\% of runs), over 3.5$\times$ higher than runner-up MiniMax M3.1 Flash (1.82 calls/traj, 15.8\%), while Hunyuan 4 Flash (18.0\%), Hunyuan 4 (17.1\%), and GLM-5.3-Flash (16.6\%) also frequently trigger web calls.
Only Gemini 4 Neon records literally \textbf{0} invalid web calls (0.0\%).

\subsubsection{How Tool Use Changes Across Turns}

Grouping all 1.49M tool calls by trajectory position exposes the lifecycle of dirty-state debugging (Figure~\ref{fig:tool-timeline}).
In the first five turns, pooled \texttt{Inspect} (\texttt{Read}+\texttt{Find}) accounts for \textbf{72.8\%} of all calls while \texttt{Modify} and \texttt{Create} are essentially \textbf{0.0\%}, reflecting intensive initial auditing of the inherited repository and reference trace.
By turns 26--50, \texttt{Modify} peaks at \textbf{22.0\%} as \texttt{Inspect} falls to 42.0\%.
Beyond turn 600 (114 lingering trajectories out of 8,426), \texttt{Inspect} climbs back to 52.5\% and \texttt{Build/test} reaches 13.9\% as stalled agents cycle between re-reading and re-running failing checks.

\reportplot{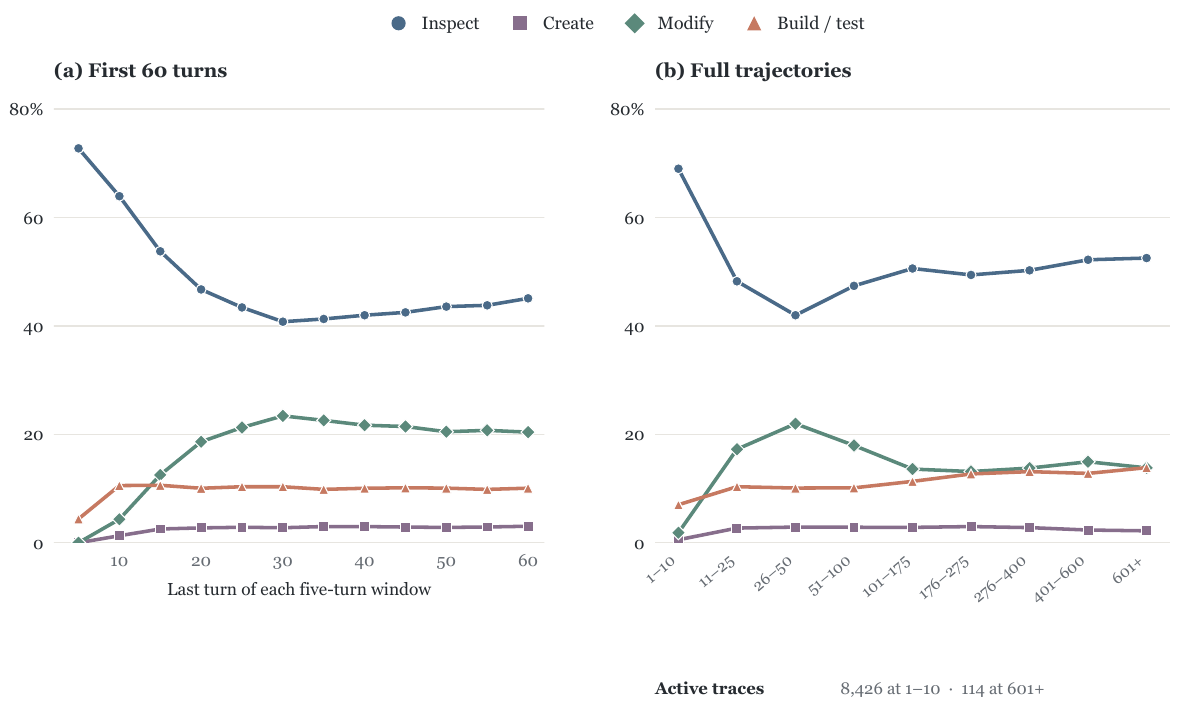}{Pooled evolution of tool-call shares across turns under Claude Code (call-weighted across all 13 models).
Panel (a) shows five-turn windows across the first 60 turns; Panel (b) tracks progressively wider windows across full trajectories.
\emph{Inspect} combines Read and Find.}

\reportplot{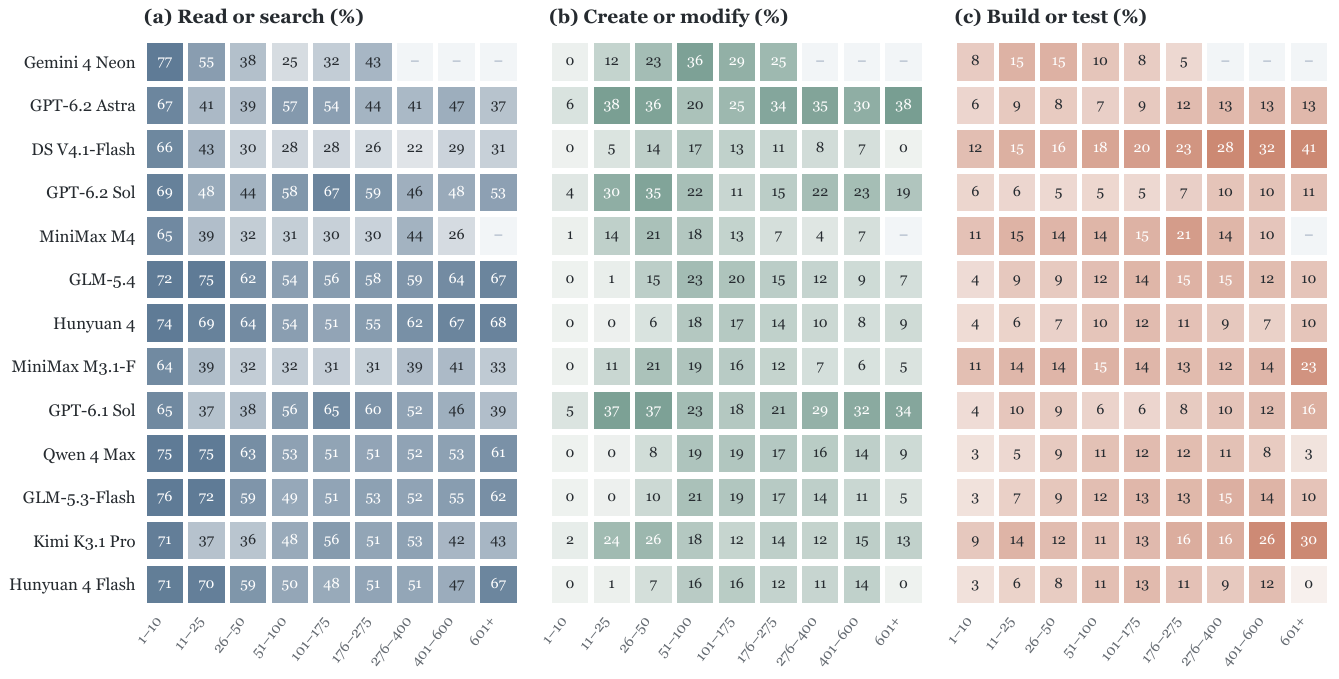}{Tool use by model and turn window across all 13 models.
Each cell reports the percentage of calls within that model and window (\texttt{--} indicates zero active trajectories).
Panels use separate color scales for (a) Read or search, (b) Create or modify, and (c) Build or test.}

\paragraph{When do agents audit, edit, and test?}
The pooled timeline conceals dramatic model-level pacing differences (Figure~\ref{fig:tool-windows}).
Gemini 4 Neon devotes 77\% of its opening 10 turns to reading, peaks its edits at turns 51--100 (36\%), and finishes 100\% of trajectories before turn 276 (zero active runs in the final three windows).
By contrast, GPT-6.2 Astra and GPT-6.1 Sol pivot to heavy editing immediately in turns 11--50 (36\%--38\% \texttt{Create/modify}), whereas DeepSeek V4.1-Flash ramps \texttt{Build/test} steadily from 12\% in turns 1--10 to \textbf{41\%} past turn 600.
Furthermore, across matched pairs, adding observed feedback cuts blind \texttt{Modify} share on editing-heavy models ($-$7.3\,pp for GPT-6.1 Sol, $-$4.0\,pp for GPT-6.2 Sol, $-$3.8\,pp for Neon, $-$3.2\,pp for Astra) while raising targeted \texttt{Find} across every model ($+$1.0 to $+$2.5\,pp).

\subsubsection{Tool Responses, Context Noise, and File Re-Reading}

Tool-call counts tell only half the story; raw tool outputs dominate working memory across SWE-Steer (Figures~\ref{fig:tool-responses} and~\ref{fig:context-use}).
In the median trajectory, tool responses occupy \textbf{81.1\%--82.7\%} of conversation characters across all three GPT-6.x models and Kimi K3.1 Pro (reaching 86.2\%--88.9\% at the 90th percentile), compared with 32.1\%--38.7\% for GLM-5.3-Flash, Qwen 4 Max, and GLM-5.4 (Figure~\ref{fig:tool-responses}a).
Intermediate tool errors remain modest across all models at 3.0\%--6.1\% (Figure~\ref{fig:tool-responses}b).

\reportplot{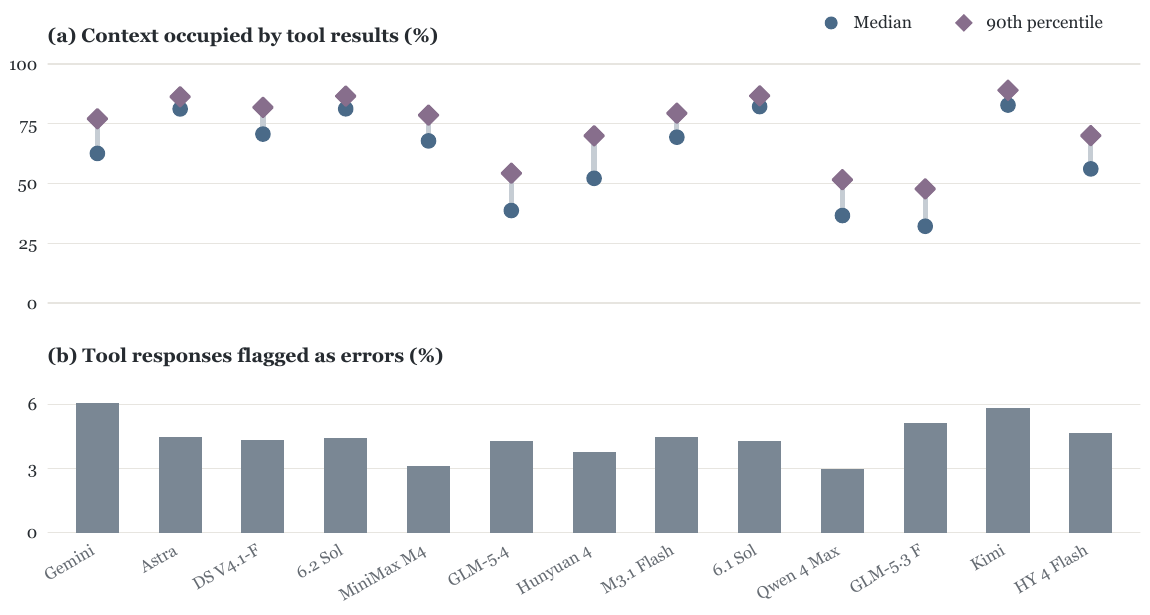}{Tool response footprint across recorded Claude Code trajectories.
Panel (a) shows median (blue circle) and 90th-percentile (purple diamond) context share occupied by tool outputs.
Panel (b) reports the fraction of tool responses flagged as errors.}

\reportplot{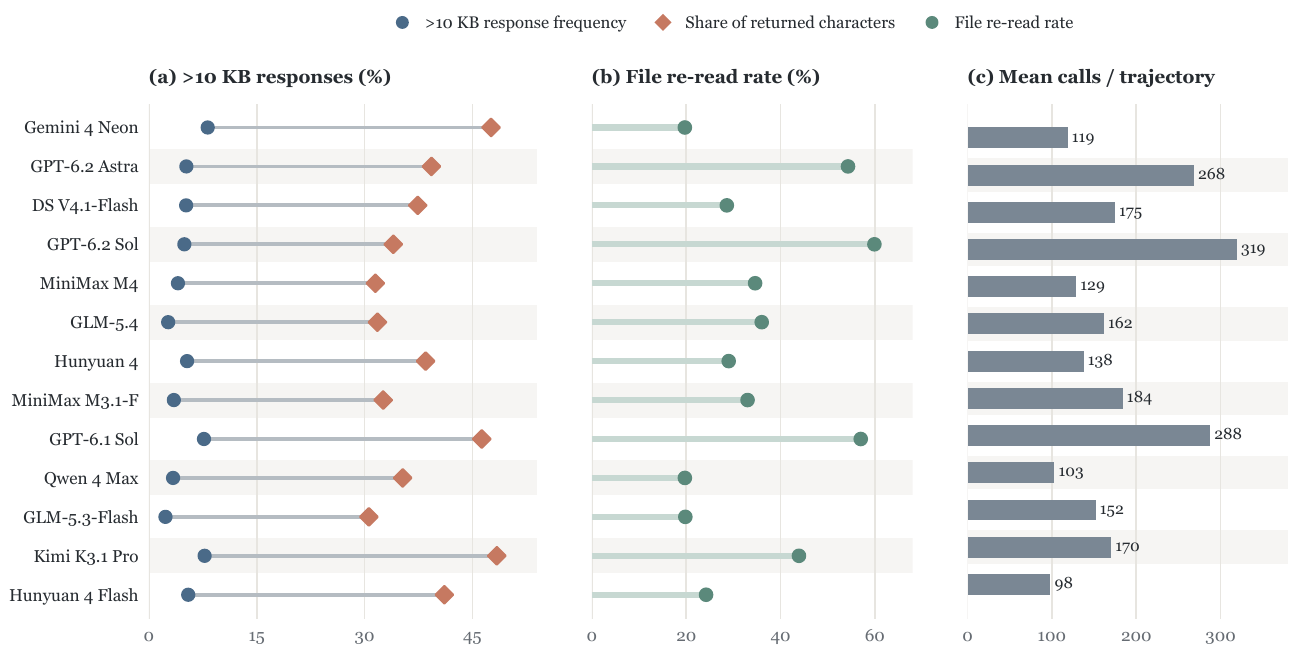}{Oversized tool outputs, repeated file access, and call volume across all 13 models.
Panel (a) contrasts the frequency of responses exceeding 10\,KB (blue circle) against their share of all returned characters (terracotta diamond).
Panel (b) reports baseline file re-read rates (\%).
Panel (c) reports mean tool calls per recorded trajectory.}

\paragraph{Oversized dumps, file re-reading, and reasoning-token accounting.}
Just \textbf{2.3\%--8.2\%} of tool responses exceed 10\,KB, yet those rare dumps generate \textbf{30.6\%--48.4\%} of all returned characters across every model (Figure~\ref{fig:context-use}a).
Because all scaffolds run with a 1M-token window, context compaction triggers in only 0.0\%--0.2\% of trajectories (just 5 events across 8,426 recorded runs), ruling out lossy truncation as a failure driver.
Even without compaction, however, GPT-6.2 Sol (59.9\%), GPT-6.1 Sol (57.0\%), and GPT-6.2 Astra (54.3\%) re-read previously viewed files more than half the time across 268--319 mean tool calls per run---echoing long-context attention degradation documented in prior studies~\citep{liu2024lostinmiddle}---whereas Gemini 4 Neon (19.7\%, 119 calls) and Qwen 4 Max (19.7\%, 103 calls) rarely re-read (Figure~\ref{fig:context-use}b--c).
Separately, output auditing on Kimi K3.1 Pro (which omits separate API reasoning counts) confirms that \textbf{60.2\%} of its SWE-Steer output tokens (43.0k of 71.4k mean output tokens per run) are internal thinking tokens.

\subsection{Source Complexity and ``The Last 1\%''}
\label{sec:complexity}

Breaking down all 13 models across the four source benchmarks exposes sharp domain specialization and an acute ``last 1\%'' barrier on whole-repository refactoring (Figure~\ref{fig:source-last1pct}).
On \textbf{SWEeper-Bench} (cross-model mean 51.3\% Pass@1, 57.3\% Pass@4), prose feedback unlocks high interactive debugging accuracy (Gemini 4 Neon reaches 71.7\% under CC and 76.3\% under Antigravity CLI).
On \textbf{DeepSWE} (mean 46.0\% Pass@1, 59.9\% Pass@4), DeepSeek V4.1-Flash leads Pass@1 (66.7\%) and surges to \textbf{91.7\% Pass@4}, showing that aggressive rewrite-and-test loops excel when deterministic unit tests exist inside the repository.
On \textbf{E2E-SWE} (mean 33.5\% Pass@1, 45.8\% Pass@4), whole-repository synthesis exhibits the widest spread (20.1\% for Hunyuan 4 Flash to 59.0\% for Gemini 4 Neon), reflecting how inherited round-1 architectural debt compounds across dozens of modules.

\reportplot{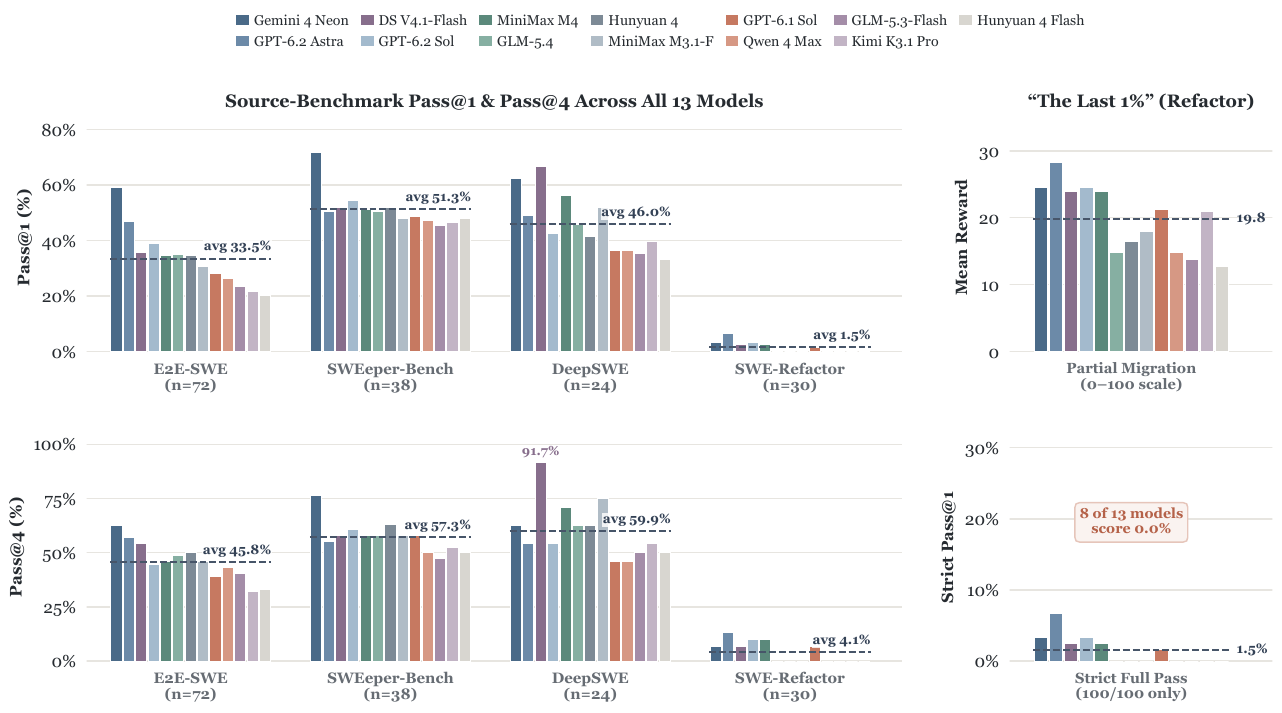}{Source-benchmark specialization and ``The Last 1\%'' bottleneck across all 13 complete Claude Code models.
Left: Pass@1 (top) and Pass@4 (bottom) across the four source benchmarks, with dashed lines marking 13-model means; DeepSeek V4.1-Flash reaches 91.7\% Pass@4 on DeepSWE while Gemini 4 Neon leads E2E-SWE and SWEeper-Bench.
Right: On SWE-Refactor-Bench, every model earns substantial partial migration progress (12.8--28.3 mean reward, top, avg 19.8), yet 8 of 13 models score literally 0.0\% on strict 100/100 full-pass verification (bottom, avg 1.5\%).}

\textbf{SWE-Refactor-Bench} provides the starkest quantitative evidence of ``The Last 1\%'' problem (Figure~\ref{fig:source-last1pct}, right).
Across all 13 models, mean partial migration reward reaches \textbf{12.8 to 28.3} (average 19.8 on the 0--100 verifier scale) as agents get builds and basic tests to compile.
Yet strict full-pass accuracy (100/100 across audit gates, behavioral equivalence, and adversarial checks) collapses to an average of \textbf{1.5\% Pass@1}, with \textbf{8 of 13 models scoring 0.0\%} and even top-scoring GPT-6.2 Astra reaching only 6.7\% Pass@1 (13.3\% Pass@4).
Agents readily get a dirty migration ``mostly working,'' but fail to eliminate residual template placeholders, mismatched OSGi metadata, or subtle edge-case regressions required for production equivalence.

\subsection{Failure Case Taxonomy and Artifact Validation}
\label{sec:validation}

\paragraph{Case studies of inherited dirty-state failures.}
Inspecting representative trajectories across SWE-Steer reveals three recurring failure mechanisms that distinguish error-state recovery from clean-start coding:
(1) \emph{Plausible-almost-correct anchoring} (\texttt{awilix-async-\allowbreak container-\allowbreak initialization}, DeepSWE): even on tasks that frontier models solve from a clean start, an inherited repository passing 23/24 feature checks and 162/162 regression checks routinely blinds unguided auditing to an uninitialized-parent scope defect, whereas two sentences of observed behavioral feedback immediately localize the fix;
(2) \emph{Inherited-design lock-in} (\texttt{igel-persist-\allowbreak feature-schema} in DeepSWE and \texttt{fw03-conduit-\allowbreak vue-to-react} in SWE-Refactor-Bench): although earlier models can complete these tasks from clean containers, starting from a deviated round-1 workspace traps successor agents into patching around broken schema hooks or half-migrated routing layers rather than rebuilding, causing persistent failures even under feedback (similarly, on SWEeper-Bench cases such as \texttt{sweeper-009} and \texttt{sweeper-067}, even the same model that solves the task cleanly fails unguided from a polluted workspace before recovering under observed feedback);
and (3) \emph{Silent build and metadata regressions} (\texttt{build02-gson-\allowbreak maven-to-gradle}, SWE-Refactor-Bench): the inherited Gradle migration compiles and passes unit tests yet ships unresolved \texttt{@project.version@} placeholders and incompatible OSGi export ranges (\texttt{2.10.1} versus \texttt{[1.5,2)}), illustrating why partial migration progress fails strict production-equivalence gates.

\paragraph{Benchmark asset and verifier validation.}
All published SWE-Steer artifacts passed deterministic integrity checks before evaluation: all 101 Docker-import archives passed independent clean-host restoration, all 164 Harbor task manifests passed native schema validation, and all 96 E2E-SWE and DeepSWE tasks use 100\% deterministic test suites.
For the 68 model-assisted verifier tasks (SWEeper-Bench with \texttt{GPT-6 Luna} and SWE-Refactor-Bench with \texttt{GPT-6 Astra}), a dedicated three-way inter-rater agreement audit across multiple judge families and human raters remains planned for our next validation milestone.

%% file: sections/discussion.tex
\section{Related Work}
\label{sec:related-work}

\subsection{Repository-Level and Long-Horizon SWE Benchmarks}

Repository-level coding evaluation progressed from single-patch GitHub issue resolution in SWE-bench~\citep{jimenez2024swebench} to human-validated subsets~\citep{openai2024sweverified}, multilingual suites~\citep{zan2025multiswebench,rashid2025swepolybench}, visual frontend domains~\citep{yang2025swebenchmm}, live contamination-resistant evaluation~\citep{zhang2025swebenchlive}, and professional long-horizon tasks~\citep{miserendino2025swelancer,deng2025swebenchpro,lu2026frontiercode}.
More recent benchmarks broaden software engineering workflows beyond issue patching: Commit0~\citep{zhao2025commit0} and E2E-SWE~\citep{ding2026e2eswe} evaluate whole-library and whole-repository generation from specification, DeepSWE~\citep{huang2026deepswe} tests original feature engineering, SWEeper-Bench~\citep{yao2026sweeperbench} probes interactive bug discovery in live web applications, SWE-Refactor-Bench~\citep{hong2026swerefactor} evaluates whole-repository stack migrations, and SWE-fficiency~\citep{ma2026swefficiency} measures real-workload performance optimization.
Across all of these suites, however, every episode begins inside a clean container at a known base commit or empty directory.
SWE-Steer builds directly on four of their official environments and native verifiers to measure a distinct axis: recovery after a frontier agent has already failed and polluted the workspace.

\subsection{Coding Agent Scaffolds, Search, and Verifier Environments}

Performance on repository-level benchmarks depends heavily on both agent scaffolds and execution verifiers.
Generalist agent-computer interfaces and code-action frameworks---including SWE-agent~\citep{yang2024sweagent}, CodeAct~\citep{wang2024codeact}, and OpenHands~\citep{wang2025openhands}---contrast with structured localization-and-repair pipelines such as AutoCodeRover~\citep{zhang2024autocoderover} and Agentless~\citep{xia2025agentless}, as well as tree-search inference scaling in SWE-Search~\citep{antoniades2025swesearch}.
In parallel, training and verification environments such as SWE-Gym~\citep{pan2025swegym}, R2E-Gym~\citep{jain2025r2egym}, and SWE-smith~\citep{yang2025swesmith} scale containerized trajectories and hybrid verifiers, echoing classic challenges around test oracles in software engineering~\citep{barr2015oracle}.
SWE-Steer keeps evaluation harness-agnostic via fresh native sessions and evaluates six production coding harnesses under identical isolated dirty states, revealing order-of-magnitude scaffold-induced efficiency differences while preserving top-tier model rankings.

\subsection{Stateful Workspaces, Residual States, and Code Cleanup}

A growing line of work examines agents operating over previously modified or evolving codebases.
Multi-round benchmarks such as SWE-Milestone~\citep{deng2026swemilestone}, EvoCode-Bench~\citep{shen2026evocodebench}, and SWE-Shift~\citep{huang2026sweshift} evaluate cumulative feature development and mid-task requirement changes across persistent workspaces, while CanItDelete~\citep{ebrahimi2026deletion} and RepoClean~\citep{yuan2026repoclean} measure whether agents remove obsolete code rather than layering workarounds.
Most closely related to our dirty-state motivation, SWE-Residual~\citep{li2026sweresidual} evaluates starting-state robustness when an agent inherits incomplete prior edits without access to the predecessor trajectory or failure notice.
SWE-Steer complements this direction by persisting both the post-failure container filesystem and the sanitized prior execution trace across single- and dual-container topologies, and by systematically pairing unguided correction against non-leaky observed-feedback correction on the exact same error state.

\subsection{Interactive Debugging, Self-Correction, and Course-Correcting Feedback}

Interactive coding environments such as InterCode~\citep{yang2023intercode}, MINT~\citep{wang2024mint}, and debug-gym~\citep{yuan2025debuggym} highlight the value of execution feedback and interactive debugging tools over static code generation.
Iterative refinement frameworks including Self-Refine~\citep{madaan2023selfrefine}, Reflexion~\citep{shinn2023reflexion}, and Self-Debugging~\citep{chen2024selfdebug} show that models can improve outputs from traces or critiques, whereas critical evaluations and surveys demonstrate that intrinsic self-correction without reliable external feedback often fails or degrades accuracy~\citep{huang2024selfcorrect,kamoi2024selfcorrection}, motivating reinforcement-learned self-correction~\citep{kumar2025score} and inference-time course-correcting process reward models such as SWE-PRM~\citep{gandhi2025sweprm}.
SWE-Steer brings this debate into full containerized long-horizon engineering: our paired results show severe same-family self-blindness without external signals (9.5\% for \texttt{GPT-6.1 Sol}) yet massive, low-regression recovery gains ($+$27.4 to $+$43.8\,pp) once supplied with concise, non-leaky behavioral feedback.

\section{Conclusion}
\label{sec:conclusion}

We proposed \textbf{SWE-Steer}, a reproducible benchmark for evaluating how coding agents diagnose and correct inherited error states in realistic software engineering environments.
By capturing 82 natural solving failures of \texttt{GPT-6.1 Sol/high} across four long-horizon benchmarks, persisting 101 independently restore-verified Docker snapshots, and pairing unguided (\mbox{\texttt{no\_feedback}}) against feedback-guided (\texttt{full\_observed\_\allowbreak feedback}) handoffs in fresh offline sessions, SWE-Steer isolates error recovery from clean-start solving.
Across 13,940 rollouts spanning 13 frontier models and six agent harnesses (with 1.49M tool calls profiled under Claude Code), unguided correction remains sharply difficult (4.9\%--38.8\%), whereas concise behavioral feedback boosts every model by $+$27.4 to $+$43.8\,pp while cutting median token usage by up to 57\%.
Cross-harness sweeps show stable rankings alongside sharp scaffold-dependent efficiency shifts, while fine-grained tool telemetry and cross-domain breakdowns highlight autonomous error auditing and long-horizon verification rigor as central frontiers for next-generation coding agents.

\section*{Limitations}

Several boundaries frame the interpretation of our benchmark release.
First, all 82 error states originate from a single first-round generator (\texttt{GPT-6.1 Sol/high}), which enables clean same-family self-blindness analysis but introduces generator-specific failure distributions.
Second, admitting only natural failures creates a selection bias toward harder tasks, so direct comparisons against external clean-start leaderboards require matched clean-start reruns under identical harnesses.
Third, Docker-import snapshots persist filesystems and volumes rather than live process memory or open sockets, requiring agents to restart services when needed.
Fourth, editorial prose feedback is intentionally lossy to prevent hidden-test leakage.
Fifth, while 96 E2E-SWE and DeepSWE tasks use 100\% deterministic tests, the remaining 68 SWEeper-Bench and SWE-Refactor-Bench tasks rely on official model-assisted verifiers.
A dedicated multi-judge and human inter-rater agreement audit remains planned for the next release.

%% file: sections/contributors.tex
\Needspace{9\baselineskip}
\section*{Contributors}

\newcommand{\coremark}{\textsuperscript{\ensuremath{\ast}}}
\newcommand{\leadmark}{\textsuperscript{\ensuremath{\nearrow}}}
\newcommand{\aff}[1]{\textsuperscript{#1}}
\noindent
Fang Niu\aff{1\ensuremath{\ast}}, Leqi Zheng\aff{1\ensuremath{\ast}}, Siyu Lin\aff{2\ensuremath{\ast}}, Yichen Gong\aff{3\ensuremath{\ast}}, Gan Luo\aff{4},
Xiaomeng Hu\aff{5}, Jiajun Zhang\aff{6}, Yue Chen\aff{2}, Tong Zhang\aff{7}, Jiwei Tang\aff{1}, Songyuanyi Lu\aff{8}, and Zeyu Zheng\aff{9\ensuremath{\nearrow}}.

{\small \coremark\ Core Contributor\qquad \leadmark\ Corresponding Tech Leader\par}

{\renewcommand{\thefootnote}{}%
\footnotetext{\hspace{-1.8em}\begin{tabular}[t]{@{}p{0.46\linewidth}@{\hspace{1.2em}}p{0.50\linewidth}@{}}
\aff{1}\,Tsinghua University & \aff{6}\,University of Science and Technology of China \\
\aff{2}\,Peking University & \aff{7}\,Zhejiang University \\
\aff{3}\,National University of Singapore & \aff{8}\,The University of Hong Kong \\
\aff{4}\,Stanford University & \aff{9}\,University of California, Berkeley \\
\aff{5}\,The Chinese University of Hong Kong & \\
\end{tabular}}}

%% file: sections/appendix.tex
\section{Construction Gates, Restoration Audit, and Provenance}
\label{sec:appendix-construction}

Every underlying failure in SWE-Steer binds its upstream repository commit, container image reference, sanitized first-round session records (raw session log, structured turn messages, and prior system prompt), post-failure Docker-import archive(s), and editorial prose summary within a unified task manifest.
During failure capture, infrastructure faults (upstream API errors, container build or dependency glitches, and evaluator timeouts) are logged separately under bounded retries and excluded from admission.

Before release packaging, all 101 Docker-import filesystem archives (63 single-container \texttt{main} archives across E2E-SWE, SWE-Refactor-Bench, and DeepSWE, plus 38 dual-container \texttt{product} and \texttt{actor} archives across 19 SWEeper-Bench tasks) passed independent clean-host restoration checks verifying image importability, artifact integrity, workspace identity, file permissions, and entry points.
All 164 Harbor task definitions passed native schema validation.
Public release anonymization is applied strictly to a separate release copy so original frozen manifests and raw evidence remain unmodified.
Host-specific prefixes are replaced by portable relative locators, while repository-relative paths, tool semantics, and diagnostic evidence remain intact.
Private evaluator materials, hidden tests, and judge endpoints are excluded from the public task package.

\section{Model Settings, Scaffolds, Sandbox Isolation, and Pricing}
\label{sec:appendix-models}

\paragraph{Models and six agent harnesses.}
All 13 primary models run under \textbf{Claude Code} with a 1M-token context window, 128k max output tokens, 85\% auto-compact threshold, and a 24-hour per-task timeout.
Non-autonomous interactive and scheduling tools (user-question prompts and cron/wakeup schedulers) are disabled so every episode runs fully unattended.
Gemini 4 Neon uses \texttt{xhigh} reasoning effort across Claude Code, Antigravity CLI, and Codex; MiniMax M4 Latest uses its default high reasoning configuration; all remaining 11 models use \texttt{max} reasoning effort.
Cross-harness sweeps evaluate five additional scaffolds: \textbf{Codex}, \textbf{Antigravity CLI}, \textbf{DeepSeek-Harness}, \textbf{Pi}, and \textbf{OpenCode}.

\paragraph{Sandbox isolation and verifier setup.}
Every solver container executes inside an isolated offline sandbox with physical network isolation, no host container-daemon access, and zero embedded API keys.
Model requests pass exclusively through a trusted host relay enforcing endpoint allowlists and host-side credential injection.
Evaluation preserves each source benchmark's native verifier and resource envelope: deterministic test suites for E2E-SWE and DeepSWE (96 tasks), the browser-driven agentic verifier with \texttt{GPT-6 Luna} for SWEeper-Bench (38 tasks), and the three-stage audit and equivalence verifier with \texttt{GPT-6 Astra} for SWE-Refactor-Bench (30 tasks).

\paragraph{Official API pricing schedule and cost accounting.}
Observed costs in Table~\ref{tab:efficiency}, Figure~\ref{fig:pareto-cost}, and Figure~\ref{fig:cache-pricing} compute pure solver spend (excluding verifier judge costs) from each trajectory's recorded uncached input, cached-input read, cache-write, and output token counts priced at published official international standard API rates (Table~\ref{tab:pricing}; per-request long-context tier above 272k tokens for GPT-6.x, and peak standard rates for DeepSeek V4.1-Flash, whose off-peak schedule is 50\% lower at \$0.26/task).
Separately, average verifier judge spend per rollout is \$0.00 for E2E-SWE and DeepSWE, \$0.02 for SWEeper-Bench, and \$12.02 for SWE-Refactor-Bench.

\begin{table}[!htbp]
\centering
\captionsetup{font=footnotesize,skip=3pt}
\caption{Official international standard API pricing (USD/1M tokens). Dashes (--) denote no separate cache-write fee (billed at Fresh In) or flat pricing with no long-context/off-peak tier; GPT-6.x long-context applies above 272k tokens.}
\label{tab:pricing}
\footnotesize
\setlength{\tabcolsep}{3.6pt}
\renewcommand{\arraystretch}{0.90}
\setlength{\aboverulesep}{1.2pt}
\setlength{\belowrulesep}{1.2pt}
\begin{tabularx}{\linewidth}{@{}>{\raggedright\arraybackslash}p{0.27\linewidth}*{4}{>{\centering\arraybackslash}X}>{\centering\arraybackslash}p{0.20\linewidth}@{}}
\toprule
\rowcolor{tablehead}
\textbf{Model} & \textbf{Fresh In} & \textbf{Cache Read} & \textbf{Cache Write} & \textbf{Output} & \textbf{Long / Off-Peak} \\
\midrule
\modelname{gemini-color}{Gemini 4 Neon} & \$3.00 & \$0.15 & -- & \$15.00 & -- \\
\rowcolor{rowalt}
\modelname{openai}{GPT-6.2 Astra} & \$8.00 & \$0.40 & \$10.00 & \$40.00 & 2$\times$ in / 1.5$\times$ out \\
\modelname{openai}{GPT-6.2 Sol} & \$2.00 & \$0.10 & \$2.50 & \$10.00 & 2$\times$ in / 1.5$\times$ out \\
\rowcolor{rowalt}
\modelname{openai}{GPT-6.1 Sol} & \$2.00 & \$0.10 & \$2.50 & \$10.00 & 2$\times$ in / 1.5$\times$ out \\
\modelname{deepseek-color}{DeepSeek V4.1-Flash} & \$0.30 & \$0.006 & -- & \$1.20 & 0.5$\times$ off-peak \\
\rowcolor{rowalt}
\modelname{minimax-color}{MiniMax M4 Latest} & \$0.80 & \$0.05 & -- & \$3.10 & -- \\
\modelname{minimax-color}{MiniMax M3.1 Flash} & \$0.15 & \$0.015 & -- & \$0.60 & -- \\
\rowcolor{rowalt}
\modelname{zhipu-color}{GLM-5.4} & \$1.40 & \$0.26 & -- & \$4.40 & -- \\
\modelname{zhipu-color}{GLM-5.3-Flash} & \$0.15 & \$0.03 & -- & \$0.50 & -- \\
\rowcolor{rowalt}
\modelname{hunyuan-color}{Hunyuan 4} & \$0.834 & \$0.042 & -- & \$2.501 & -- \\
\modelname{hunyuan-color}{Hunyuan 4 Flash} & \$0.070 & \$0.010 & -- & \$0.281 & -- \\
\rowcolor{rowalt}
\modelname{qwen-color}{Qwen 4 Max} & \$1.50 & \$0.075 & -- & \$4.50 & -- \\
\modelname{kimi-color}{Kimi K3.1 Pro} & \$2.00 & \$0.20 & \$2.00 & \$10.00 & -- \\
\bottomrule
\end{tabularx}
\end{table}